\documentclass[prd,superscriptaddress,amsfonts,amssymb,amsmath,showpacs,twocolumn,nofootinbib]{revtex4-2}
\usepackage{bm}
\usepackage{amsfonts}
\usepackage{latexsym}
\usepackage{graphicx}
\usepackage{amsmath}
\usepackage{palatino}
\usepackage{xcolor} 
\usepackage{mathpazo}
\usepackage{xcolor}
\usepackage{rotating}
\usepackage{adjustbox}
\usepackage{tensor}
\usepackage{textcomp}
\usepackage{float}
\usepackage{booktabs}
\usepackage{dcolumn}
\usepackage[titletoc]{appendix}
\usepackage{booktabs}
\usepackage{multirow}
\usepackage{hyperref}
\hypersetup{colorlinks,citecolor=blue}
\usepackage{amsmath}
\usepackage{xcolor}
\usepackage{orcidlink}
\usepackage{epsfig}
\usepackage{caption}
\usepackage{subcaption}
\usepackage{commath}

\hypersetup{colorlinks,citecolor=blue}
\hypersetup{colorlinks=true,linkcolor=magenta,filecolor=magenta,    urlcolor=blue}

\def\be{\begin{equation}}
\def\ee{\end{equation}}
\def\bea{\begin{eqnarray}}
\def\eea{\end{eqnarray}}

\begin{document}

\title{Cosmological Implications of the Interacting Metastability in Emergent Dark Energy}

\author{Himanshu Chaudhary}
\email{himanshu.chaudhary@ubbcluj.ro,\\
himanshuch1729@gmail.com}
\affiliation{Department of Physics, Babeș-Bolyai University, Kogălniceanu Street, Cluj-Napoca, 400084, Romania}
\affiliation{Research Center of Astrophysics and Cosmology, Khazar University, Baku, AZ1096, 41 Mehseti Street, Azerbaijan}

\author{Salvatore Capozziello}
\email{capozziello@na.infn.it}
\affiliation{Dipartimento di Fisica ``E. Pancini", Universit\`a di Napoli ``Federico II", Complesso Universitario di Monte Sant’ Angelo, Edificio G, Via Cinthia, I-80126, Napoli, Italy,}
\affiliation{Istituto Nazionale di Fisica Nucleare (INFN), sez. di Napoli, Via Cinthia 9, I-80126 Napoli, Italy,}
\affiliation{Scuola Superiore Meridionale, Via Mezzocannone 4, I-80134, Napoli, Italy.} 

\author{Dhruba Jyoti Gogoi}
\email{moloydhruba@yahoo.in}
\affiliation{Department of Physics, Madhabdev University, Narayanpur, Lakhimpur 784164, Assam, India}

\author{G. Mustafa}
\email{gmustafa3828@gmail.com}
\affiliation{Department of Physics,
Zhejiang Normal University, Jinhua 321004, People’s Republic of China}

\author{Chengxun Yuan}
\email{yuancx@hit.edu.cn}
\affiliation{School of Physics, Harbin Institute of Technology, Harbin 150001, People's Republic of China}

\begin{abstract}
The nature of dark energy remains one of the most fundamental open questions in modern cosmology. Among the proposed extensions of the standard cosmological model, interacting dark energy scenarios provide a physically motivated framework for exploring possible energy exchange within the dark sector and the dynamical evolution of cosmic acceleration. In this work, we present a comprehensive observational study of the Interacting Metastable Emergent Dark Energy (IMEDE) model using the Dark Energy Spectroscopic Instrument Data Release 2 (DESI DR2) baryon acoustic oscillation measurements, together with Planck PR4 CamSpec cosmic microwave background observations and three independent Type Ia supernova compilations: Pantheon$+$, DES-Dovekie, and Union3. We find that the IMEDE model provides a better fit than the standard $\Lambda$CDM cosmology for all dataset combinations, with Gaussian significances ranging from $2.37\sigma$ to $3.14\sigma$. Both information criteria (AIC and DIC) and Bayesian model comparison favour the IMEDE model over $\Lambda$CDM, even after accounting for the additional model parameters. The IMEDE model shows better agreement with several DESI DR2 BAO distance measurements, particularly in the intermediate redshift range $0.51\leq z\leq1.32$. The reconstructed dark energy equation of state shows a transition from a phantom phase to a quintessence phase, crossing the phantom divide at $z\simeq0.45$-$0.48$, characteristic of a Quintom-B dark energy scenario. Despite the statistical preference for the IMEDE model over $\Lambda$CDM, the $H_0$ tension remains unsolved. More importantly, the interaction parameter $Q$ remains consistent with zero within $1\sigma$ for all dataset combinations, indicating no statistical evidence for a non-zero dark-sector interaction ($Q\neq0$).
\end{abstract}

\maketitle

\section{Introduction}\label{sec_1}
The $\Lambda$ Cold Dark Matter ($\Lambda$CDM) model serves as the standard cosmological paradigm, providing a comprehensive description of large-scale structure, cosmic microwave background (CMB) anisotropies, and the background expansion history of the Universe. This model assumes a spatially flat geometry dominated by CDM and a cosmological constant ($\Lambda$), which drives the accelerated expansion observed at late times \cite{Planck:2018vyg,SupernovaSearchTeam:1998fmf,Copeland:2006wr,Sahni:1999gb}. Despite its empirical success, the $\Lambda$CDM framework presents significant theoretical difficulties and increasing observational inconsistencies \cite{Park:2017xbl,Hu:2023jqc}.

Theoretically, the model is limited by the cosmological constant problem, characterized by the extensive magnitude difference between the observed $\Lambda$ value and the vacuum energy density predicted by quantum field theory, which introduces a strict fine-tuning requirement 
\cite{Tian:2019enx,SolaPeracaula:2024nsz,Diaz-Pachon:2024nsq}. Another limitation is the coincidence problem, which concerns the comparable magnitudes of dark energy and dark matter densities strictly in the present epoch~\cite{Perivolaropoulos:2021jda,Velten:2014nra}. 
Observationally, the model shows discrepancies between early-universe predictions and late-time local measurements, specifically the Hubble ($H_0$) tension and the structure growth ($S_8$) tension 
\cite{di2021realm,verde2019tensions,di2025cosmoverse,
Pantos:2026koc,wright2025kids,DES:2026zjp}. 

In particular, within the standard $\Lambda$CDM framework, the Planck CMB observations provide a value of $H_0=67.36\pm0.54~\mathrm{km\,s^{-1}\,Mpc^{-1}}$
~\cite{aghanim2020planck}, which differs from the local distance-ladder measurement of $H_0=73.04\pm1.04~\mathrm{km\,s^{-1}\,Mpc^{-1}}$ 
reported by the SH0ES Collaboration~\cite{riess2022comprehensive} 
at the $4.85\sigma$ level. More recently, the $H_0$ 
Distance Network (H0DN) Collaboration, combining several distance indicators while accounting for their correlations, reported a local measurement of 
$H_0=73.50\pm0.81~\mathrm{km\,s^{-1}\,Mpc^{-1}}$
~\cite{h0dn2026local}. This measurement differs from the Planck $\Lambda$CDM prediction at the $6.31\sigma$ level. Furthermore, the combined CMB observations from Planck, SPT, and ACT provide a value of $H_0=67.24\pm0.35~\mathrm{km\,s^{-1}\,Mpc^{-1}}$
~\cite{camphuis2026spt}, while the DESI DR2 BAO observations combined with Big Bang Nucleosynthesis (BBN) provide $H_0=68.51\pm0.58~\mathrm{km\,s^{-1}\,Mpc^{-1}}$
~\cite{abdul2025desi}, within the flat $\Lambda$CDM 
framework. These values differ from the H0DN measurement by $7.1\sigma$ and $5.0\sigma$, respectively, further highlighting the severity of the $H_0$ tension. These issues have motivated the development of alternative theoretical formulations, such as dynamical dark energy models
~\cite{Yang:2021eud,Cai:2026swf,Dinda:2024kjf,
Chevallier:2000qy,Jassal:2004ej}, interacting dark sectors
~\cite{Giare:2024smz,Li:2025owk,Clemson:2011an,
Li:2014eha,Xia:2016vnp}, and modified theories of gravity 
\cite{Clifton:2011jh,Dolgov:2003px,KumarSharma:2022qdf,DeFelice:2010aj,Tsujikawa:2007xu,Sharma:2019yix}.

An important aspect for understanding the implications of dynamical dark energy models for the $H_0$ tension is the negative correlation between the dark energy equation of state (EoS) and $H_0$. As shown 
in~\cite{Vagnozzi:2018jhn,Vagnozzi:2019ezj,Alestas:2020mvb,Banerjee:2020xcn,Lee:2022cyh,Colgain:2025nzf}, changing the dark energy EoS from $w(z)=-1$ ($\Lambda$CDM) to $w(z)>-1$ (quintessence \cite{ratra1988cosmological}) generally leads to a lower value of $H_0$, whereas a phantom-like EoS~\cite{caldwell2002phantom}, $w(z)<-1$, typically favours a higher value of $H_0$.

The Baryon Acoustic Oscillation (BAO) measurements from the Dark Energy Spectroscopic Instrument (DESI) Data Release 2 (DR2) provide new insights into the nature of dark energy, showing intriguing hints of dynamical dark energy~\cite{abdul2025desi}. When DESI DR2 is combined with CMB observations, the $w_0w_a$CDM model shows a preference for dynamical dark energy over the $\Lambda$CDM model at the $3.1\sigma$ level, characterized by the Quintom-B behavior ($w_0>-1$, $w_a<0$, and $w_0+w_a<-1$)~\cite{Cai:2025mas}. The inclusion of the Pantheon$+$, Union3, and DESY5 Type Ia supernova datasets further strengthens these hints, increasing the significance to $2.8\sigma$, $3.8\sigma$, and $4.2\sigma$, respectively. Later, the DESY5 dataset was recalibrated and released as DES-Dovekie~\cite{DES:2025sig}. Using this updated supernova compilation, the hints of dynamical dark energy persist at the $3.2\sigma$ level, although the significance is reduced compared to the $4.2\sigma$ obtained with the original DESY5 dataset.

This preference necessitates the re-evaluation of phenomenological frameworks, including emergent dark energy models. The emergent dark energy paradigm provides an alternative to the cosmological constant by considering dark energy as a component that remains subdominant throughout most of the cosmic history and becomes dominant only at late times. This idea was first realized phenomenologically through the Phenomenologically Emergent Dark Energy (PEDE) model~\cite{li2019simple}, which describes the emergence of dark energy without introducing any additional parameters beyond $\Lambda$CDM. To allow greater flexibility in the emergence of dark energy, the PEDE model was later extended to the Generalized Emergent Dark Energy (GEDE) parameterization \cite{Li:2020ybr} and subsequently to the Modified Emergent Dark Energy model~\cite{benaoum2022modified}. In these models, the dark energy density is negligible in the early Universe, preserving the standard radiation- and matter-dominated epochs, and becomes significant only at late times to drive the observed cosmic acceleration. This emergent behavior is introduced to alleviate the coincidence problem while providing a testable framework for investigating the $H_0$ and $S_8$ tensions.

However, both PEDE and GEDE have a limitation in describing the dynamical nature of dark energy, as they do not allow the dark energy EoS to cross the phantom divide ($w=-1$). This limitation becomes particularly relevant in light of recent cosmological observations suggesting a possible transition between the phantom ($w<-1$) and quintessence ($w>-1$) regimes. Motivated by this possibility, recently, \cite{Li:2026hwq} introduced the Metastable Emergent Dark Energy (MEDE) model to describe late-time dark energy emergence and accommodate a smooth phantom crossing ($w=-1$). The MEDE model retains the main features of the emergent dark energy paradigm while introducing two additional parameters beyond $\Lambda$CDM: the transition redshift $z_t$, which determines the epoch of phantom-divide crossing, and the variation amplitude $\Delta$, which controls 
the departure of the dark energy EoS from $w=-1$.

Constrained by \textit{Planck} PR4 and DESI DR2 BAO observations, the authors found a transition redshift of $z_t=0.500^{+0.130}_{-0.110}$ and a lower bound on the variation amplitude of $\Delta>1.12$. The inclusion of Pantheon$+$ and DES-Dovekie data further tightens the constraints, with $z_t=0.425^{+0.084}_{-0.120}$ and 
$0.418^{+0.070}_{-0.085}$, and 
$\Delta=0.87^{+0.29}_{-0.35}$ and $1.03\pm0.32$, 
respectively. The MEDE framework is preferred over 
$\Lambda$CDM in terms of the DIC, with 
$\Delta\mathrm{DIC}=-6.53$, $-9.29$, and $-11.36$ 
for CMB + DESI DR2, CMB + DESI DR2 + Pantheon$+$, 
and CMB + DESI DR2 + DES-Dovekie, respectively. 
Furthermore, it performs comparably to the CPL 
parameterization, offering a dynamical alternative 
that preserves established early-Universe physics.

Another well-motivated extension of the standard cosmological model involves allowing a non-gravitational interaction between dark matter (DM) and dark energy (DE). Interacting dark energy (IDE) models have attracted considerable attention because they preserve the observational successes of the $\Lambda$CDM model while offering a possible mechanism to alleviate some of the existing cosmological tensions \cite{Kumar:2016zpg,Murgia:2016ccp,DiValentino:2017iww,Kumar:2021eev,Pan:2023mie,Benisty:2024lmj}. In these models, the energy exchange between the dark sector components is governed by an interaction term $Q$, usually parameterized through a dimensionless coupling parameter $Q$. Such interactions can modify both the background expansion history and the growth of cosmic structures, providing a richer phenomenology than non-interacting dark energy models. This motivates extending the MEDE framework by incorporating a dark sector interaction, leading to the Interacting Metastable Emergent Dark Energy (IMEDE) model investigated in this work.

The primary objective of this work is to investigate whether the IMEDE model can alleviate the $H_0$ tension while remaining consistent with current cosmological observations. We further investigate whether introducing an interaction between dark matter and dark energy is supported by current cosmological observations and whether the IMEDE parameterization accommodates the dynamical phantom-crossing behavior indicated by the DESI DR2 background expansion data. Finally, through the evaluation of the interaction parameter $Q$ together with the metastable dark energy parameters ($z_t$ and $\Delta$), we quantify the statistical preference for the IMEDE model relative to the $\Lambda$CDM paradigm using Bayesian evidence.

The paper is structured as follows: Section~\ref{sec_2} presents the theoretical framework and mathematical formulation of the IMEDE model. Section~\ref{sec_3} describes the observational datasets and the MCMC methodology used in this work. Section~\ref{sec_4} presents the cosmological parameter constraints, investigates the implications for the $H_0$ and $S_8$ tensions, examines the statistical preference for an interaction between dark matter and dark energy, and discusses the evolution of the dark energy EoS together with the overall cosmological implications of the IMEDE model. Finally, the main conclusions are summarized in Section~\ref{sec_5}.

\section{Theoretical background}\label{sec_2}
A possible interaction between dark matter and dark energy provides a well-motivated extension of the standard cosmological model. In the absence of a fundamental theory describing the dark sector, a phenomenological fluid description is commonly used, in which dark matter (DM) and dark energy (DE) are treated as two interacting fluids exchanging energy and momentum. Within this framework, the energy-momentum tensors of the two components are not conserved separately, but satisfy
\begin{equation}
    \nabla_\mu T^{\mu\nu}_{(k)}=\mathcal{Q}^{\nu}_{(k)},
\end{equation}
where the index $k$ denotes either DM or DE, and 
$\mathcal{Q}^{\nu}_{(k)}$ characterizes the energy-momentum exchange between the two sectors. The conservation of the total energy-momentum 
tensor, imposed by the Bianchi identities, requires $\mathcal{Q}^{\nu}_{\rm de}=-\mathcal{Q}^{\nu}_{\rm dm}$. At the background level, we consider only energy exchange, $\mathcal{Q}^{0}_{\rm dm}=-\mathcal{Q}^{0}_{\rm de}=\mathcal{Q}/a$, while the spatial components vanish, i.e., $\mathcal{Q}^{i}_{(k)}=0$.

Assuming dark matter to be cold and pressureless, the background continuity equations become
\begin{equation}
    \dot{\rho}_{\mathrm{dm}} + 3\mathcal{H}\rho_{\mathrm{dm}}
    = a^2 \mathcal{Q}^0_{\mathrm{dm}}
    = a\mathcal{Q},
\end{equation}
\begin{equation}
    \dot{\rho}_{\mathrm{de}} 
    + 3\mathcal{H}(1+w)\rho_{\mathrm{de}}
    = a^2 \mathcal{Q}^0_{\mathrm{de}}
    = -a\mathcal{Q},
\end{equation}
where an overdot denotes differentiation with respect to conformal time, $\mathcal{H}=aH$ is the conformal Hubble parameter, and $w\equiv w(a)$ is the dark energy EoS. A positive 
interaction term ($\mathcal{Q}>0$) corresponds to energy transfer from dark energy to dark matter, whereas $\mathcal{Q}<0$ describes the opposite direction of energy flow~\cite{Olivares:2005tb}.

We assume the interaction between dark matter and dark energy to be of the form
\begin{equation}
    \mathcal{Q}=H Q \rho_{\mathrm{de}},
\end{equation}
where $Q$ is the dimensionless coupling constant. The corresponding analytical solutions of the background continuity 
equations are
\begin{equation}
    \rho_{\mathrm{dm}}
    =\rho_{\mathrm{dm},0}a^{-3}
    +\rho_{\mathrm{de},0}a^{-3}
    Q\int_{1}^{a}
    \frac{a'^2e^{\zeta(a')}}
    {(a')^{Q}}\,
    {\rm d}a',
\end{equation}
\begin{equation}
    \rho_{\mathrm{de}}
    =\rho_{\mathrm{de},0}
    \frac{e^{\zeta(a)}}
    {a^{Q}},
\end{equation}
where
\[
\zeta(a)=\int_a^1
\frac{3[1+w(a')]}{a'}
\,{\rm d}a'.
\]

Within the conventional fluid description, the linear perturbation equations for dark matter and dark energy in the synchronous gauge, following the energy-momentum transfer prescription presented in~\cite{Hoerning:2023hks,Valiviita:2008iv,
Gavela:2010tm,DaCosta:2014vsr,deCesare:2021wmk,Ma:1995ey}, are given by

\begin{align}\label{eq_7}
\dot{\delta}_{\mathrm{dm}}
=&-\theta_{\mathrm{dm}}
-\frac{\dot h}{2}
+\mathcal{H}Q\frac{\rho_{\mathrm{de}}}{\rho_{\mathrm{dm}}}
(\delta_{\mathrm{de}}-\delta_{\mathrm{dm}})\notag\\
&+Q\frac{\rho_{\mathrm{de}}}{\rho_{\mathrm{dm}}}
\left(\frac{k v_T}{3}+\frac{\dot h}{6}\right),
\end{align}

\begin{equation}
    \dot{\theta}_{\mathrm{dm}}
    =-\mathcal{H}\theta_{\mathrm{dm}}
    \left(1+Q\frac{\rho_{\mathrm{de}}}{\rho_{\mathrm{dm}}}\right),
\end{equation}

\begin{align}
    \dot{\delta}_{\mathrm{de}}
    =&-(1+w)\left(\theta_{\mathrm{de}}+\frac{\dot h}{2}\right)
    -\frac{3\mathcal{H}\theta_{\mathrm{de}}}{k^2}\dot w
    -Q\left(\frac{k v_T}{3}+\frac{\dot h}{6}\right)\notag\\
    &-3\mathcal{H}(c_s^2-w)
    \left[
    \delta_{\mathrm{de}}
    +\{3(1+w)+Q\}
    \frac{\mathcal{H}\theta_{\mathrm{de}}}{k^2}
    \right],
\end{align}

\begin{equation}\label{eq_11}
    \dot{\theta}_{\mathrm{de}}
    =-\mathcal{H}(1-3c_s^2)\theta_{\mathrm{de}}
    +\frac{Q\mathcal{H}\theta_{\mathrm{de}}}{1+w}(1+c_s^2)
    +\frac{k^2c_s^2}{1+w}\delta_{\mathrm{de}}.
\end{equation}

Here, $\delta_{\mathrm{dm}}$ and $\delta_{\mathrm{de}}$ denote the density contrasts, while $\theta_{\mathrm{dm}}$ and $\theta_{\mathrm{de}}$ are the corresponding velocity divergences of dark matter and dark energy. The parameter $c_s^2$ is the physical sound speed of dark energy. Following the original MEDE scenario~\cite{Li:2026hwq}, we used $c_s^2=1$ to avoid small-scale gradient instabilities. The adiabatic sound speed in the interacting scenario is given by $c_a^2=w-\dot{w}/[\mathcal{H}\{3(1+w)+Q\}]$, which reduces to $c_a^2=w$ for a constant dark energy EoS, provided $\dot{\rho}_{\rm de}\neq0$. The quantity $v_T$ represents the centre-of-mass velocity of the total fluid, defined as $(1+w_T)v_T=\sum_a(1+w_a)\Omega_av_a$. The additional contributions in the density perturbation equations arise from the perturbation of the Hubble expansion rate, $\delta H$~\cite{Hoerning:2023hks}.

\subsection{Interacting Metastable Emergent Dark Energy}
In this work, we investigate the IMEDE model, in which the MEDE scenario is extended by allowing an interaction between cold dark matter and dark energy. Following~\cite{Li:2026hwq}, the dark energy EoS is given by
\begin{equation}\label{eq_imede_eos}
w(z)=-1-\Delta\tanh\!\left[
\log_{10}\!\left(\frac{1+z}{1+z_t}\right)\right].
\end{equation}
Here, $z_t$ denotes the transition redshift at which the EoS crosses the phantom divide for $\Delta\neq0$, while $\Delta$ controls the amplitude of dark energy evolution.

An important feature of this parametrization is that the hyperbolic tangent form of the EoS naturally allows a crossing of the phantom divide ($w=-1$). For $\Delta>0$, the dark energy EoS evolves from a phantom phase ($w<-1$) at $z>z_t$ to a quintessence phase ($w>-1$) at  $z<z_t$, corresponding to Quintom-B evolution. From a theoretical perspective, such a transition cannot be achieved in conventional single-field quintessence or phantom models but can be realized in multi-field scalar models or suitable effective field theory frameworks, subject to the corresponding stability conditions. Rather than considering a specific underlying field theory, we used Eq.~\eqref{eq_imede_eos} as a phenomenological parametrization that mimics Quintom-B dynamics. For a more detailed discussion, we refer the reader to Section~5 of~\cite{Cai:2025mas}.

Another important feature of the MEDE scenario is the emergent nature of dark energy, which remains subdominant at early times and becomes dominant at late times. Unlike the cosmological constant, its energy density evolves with redshift, modifying the late-time expansion history of the Universe. The interaction between dark matter and dark energy is described by the coupling parameter $Q$. In the limit $\Delta\rightarrow0$, the EoS reduces to $w(z)=-1$, while for $Q=0$, the IMEDE model reduces to the non-interacting MEDE scenario. The standard $\Lambda$CDM cosmology is recovered when both $\Delta=0$ and $Q=0$.

The stability of interacting dark energy perturbations can be examined through the dimensionless parameter introduced in~\cite{Gavela:2010tm}, defined as
\begin{equation}\label{eq_doom_factor}
d(a)\equiv
\frac{\mathcal{Q}}{3H\rho_{\mathrm{de}}(1+w)}
=\frac{Q}{3(1+w)}.
\end{equation}
Within the conventional fluid description, the condition 
$d<0$ is associated with the avoidance of interaction-induced early-time large-scale instabilities. Using 
Eq.~(\ref{eq_imede_eos}), we obtain
\begin{equation}
d(z)=
-\frac{Q}{
3\Delta\tanh\!\left[
\log_{10}\!\left(\frac{1+z}{1+z_t}\right)
\right]}.
\end{equation}
For Quintom-B evolution, $d<0$ requires $Q>0$ before 
the phantom-divide crossing and $Q<0$ after the crossing, while $d(z)$ becomes undefined at $z=z_t$ for $Q\neq0$. Thus, no constant non-zero coupling can satisfy this condition throughout the cosmological evolution. We therefore used a uniform prior $Q\in[-2,2]$ to explore both directions of energy transfer without assuming perturbative stability throughout this parameter range.

To examine the regularity of dark energy perturbations across the phantom divide, we differentiate Eq.~(\ref{eq_imede_eos}) 
with respect to conformal time,
\begin{equation}
\dot{w}(a)=\frac{\Delta\mathcal{H}}{\ln10}
\operatorname{sech}^{2}\!\left[
\log_{10}\!\left(\frac{a_t}{a}\right)\right],
\end{equation}
where $a_t=(1+z_t)^{-1}$. At the transition epoch, 
$w(a_t)=-1$ and $\dot{w}(a_t)=\Delta\mathcal{H}_t/\ln10$. 
For $\Delta>0$, expanding around the corresponding conformal 
time $\eta_t$ gives
\begin{equation}
1+w=
\frac{\Delta\mathcal{H}_t}{\ln10}
(\eta-\eta_t)
+\mathcal{O}\!\left[(\eta-\eta_t)^2\right].
\end{equation}
To examine the potentially singular terms proportional 
to $(1+w)^{-1}$, we rewrite Eq.~(\ref{eq_11}) as
\begin{equation}
\dot{\theta}_{\mathrm{de}}
=-\mathcal{H}(1-3c_s^2)\theta_{\mathrm{de}}
+\frac{\mathcal{F}}{1+w},
\end{equation}
where
\begin{equation}
\mathcal{F}\equiv
Q\mathcal{H}(1+c_s^2)\theta_{\mathrm{de}}
+k^2c_s^2\delta_{\mathrm{de}}.
\end{equation}
For finite $\theta_{\mathrm{de}}$ and 
$\dot{\theta}_{\mathrm{de}}$, regularity requires
\begin{equation}\label{eq_regularity}
\mathcal{F}=\mathcal{O}(1+w).
\end{equation}
For $c_s^2=1$, this condition at $a=a_t$ reduces to
\begin{equation}
k^2\delta_{\mathrm{de}}(a_t)
=-2Q\mathcal{H}_t\theta_{\mathrm{de}}(a_t).
\end{equation}
If this condition is satisfied and the perturbation variables are continuously differentiable, the potentially singular term admits the finite limit
\begin{equation}\label{eq_finite_limit}
\lim_{w\rightarrow-1}\frac{\mathcal{F}}{1+w}
=\left.\frac{\dot{\mathcal{F}}}{\dot{w}}\right|_{a_t}
=\frac{\ln10}{\Delta\mathcal{H}_t}
\left.\dot{\mathcal{F}}\right|_{a_t}.
\end{equation}
In the non-interacting limit ($Q=0$), regularity requires $\delta_{\mathrm{de}}(a_t)=0$ for $k\neq0$, assuming a finite and continuously differentiable fluid velocity. However, these conditions are not automatically satisfied by the conventional fluid perturbation equations.

In our analysis, we used the parametrized post-Friedmann 
(PPF) prescription~\cite{fang2008crossing} in CAMB rather than directly integrating Eq.~(\ref{eq_11}) across the phantom divide. The PPF prescription evolves an auxiliary perturbation variable $\Gamma$ according to
\begin{equation}\label{eq_ppf_gamma}
\dot{\Gamma}=\mathcal{H}
\left[
\frac{S_{\Gamma}}{1+c_{\Gamma}^{2}k_H^{2}}
-\left(1+c_{\Gamma}^{2}k_H^{2}\right)\Gamma
\right],
\end{equation}
where $k_H=k/\mathcal{H}$, $c_{\Gamma}$ characterizes the transition scale, and $S_{\Gamma}$ is the source term. The absence of an explicit factor $(1+w)^{-1}$ allows $\Gamma$ to evolve regularly across the phantom divide, provided that the source term and reconstructed 
energy-momentum perturbations remain finite. For interacting dark energy, this requires the consistent inclusion of energy-momentum transfer contributions in the PPF closure.

\begin{figure*}
\begin{subfigure}{.49\textwidth}
\includegraphics[width=\linewidth]{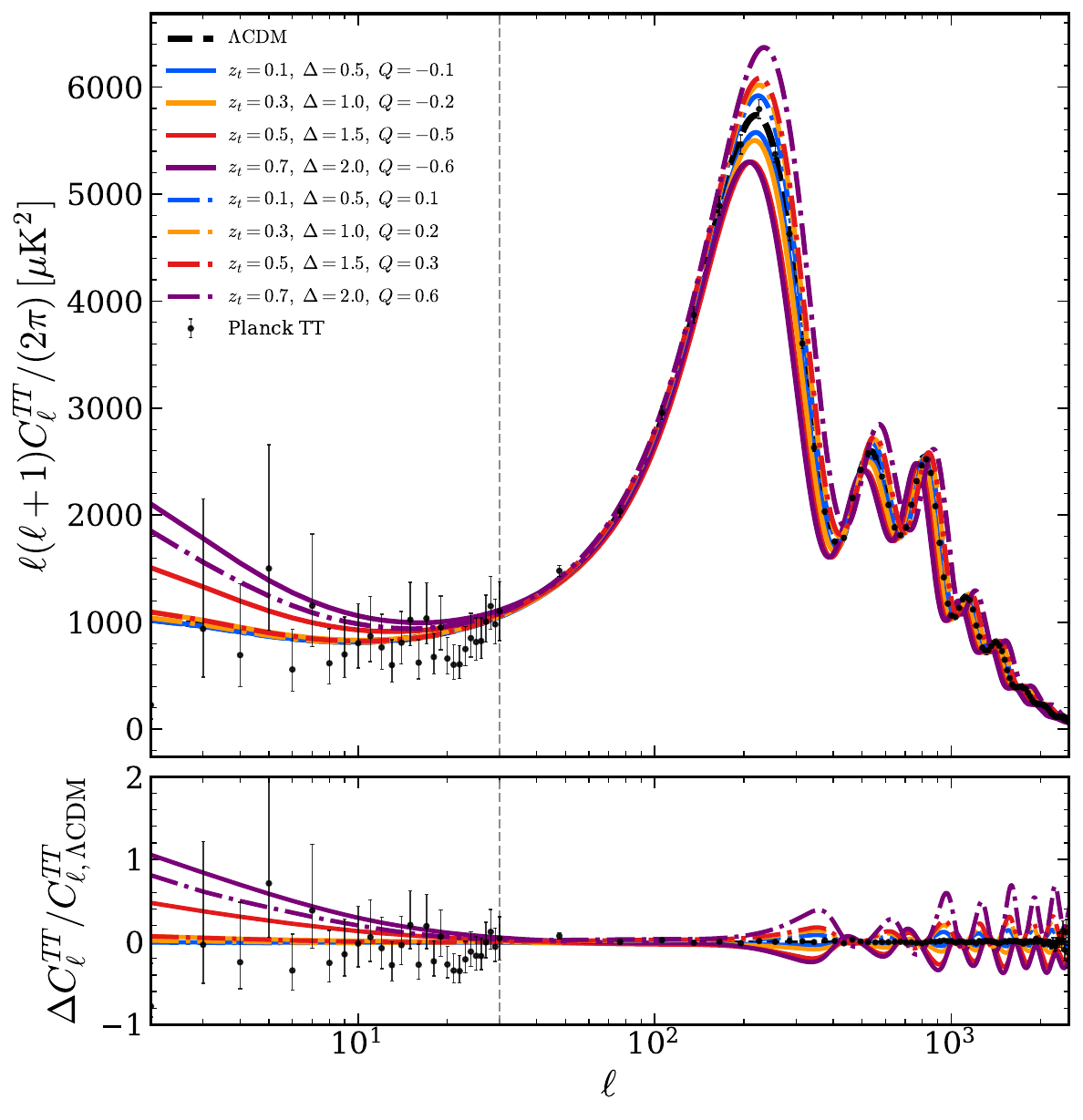}
\end{subfigure}
\hfil
\begin{subfigure}{.49\textwidth}
\includegraphics[width=\linewidth]{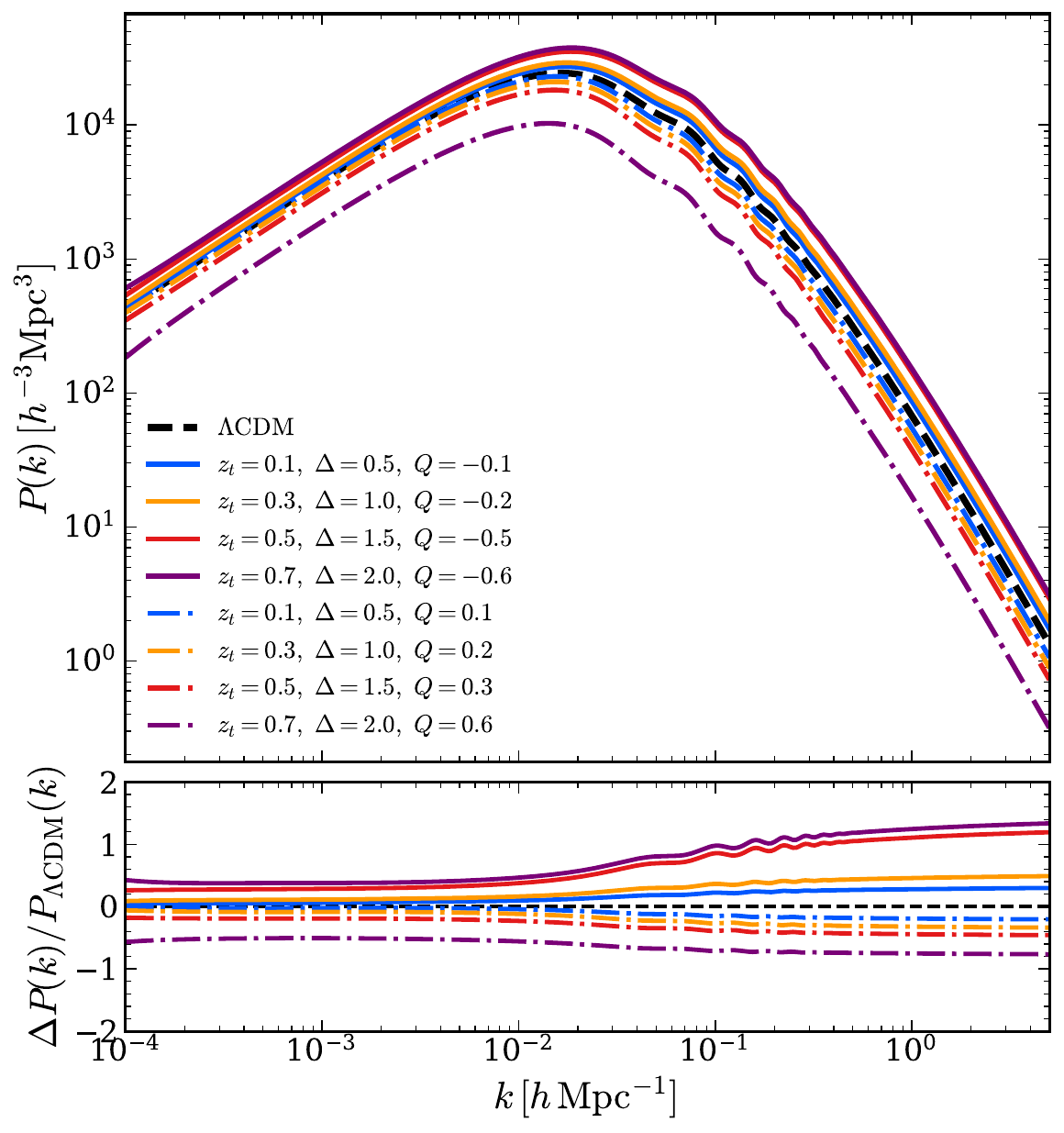}
\end{subfigure}
\caption{The upper-left and upper-right panels show the CMB temperature power spectrum, $C_\ell^{TT}$, and the linear matter power spectrum, $P(k)$, respectively, while the corresponding lower panels show their fractional differences with respect to the $\Lambda$CDM model. The black dashed curves represent the $\Lambda$CDM predictions, while the colored curves represent the IMEDE model for several representative combinations of the parameters $(z_t,\Delta,Q)$, with all other cosmological parameters fixed to their fiducial values. The solid and dash-dotted curves correspond to negative ($Q<0$) and positive ($Q>0$) values of the interaction parameter, respectively. The black data points with error bars represent the Planck TT measurements, while the vertical grey dashed line marks $\ell=30$.}\label{fig_1}
\end{figure*}

\begin{figure}
\centering
\includegraphics[scale=0.41]{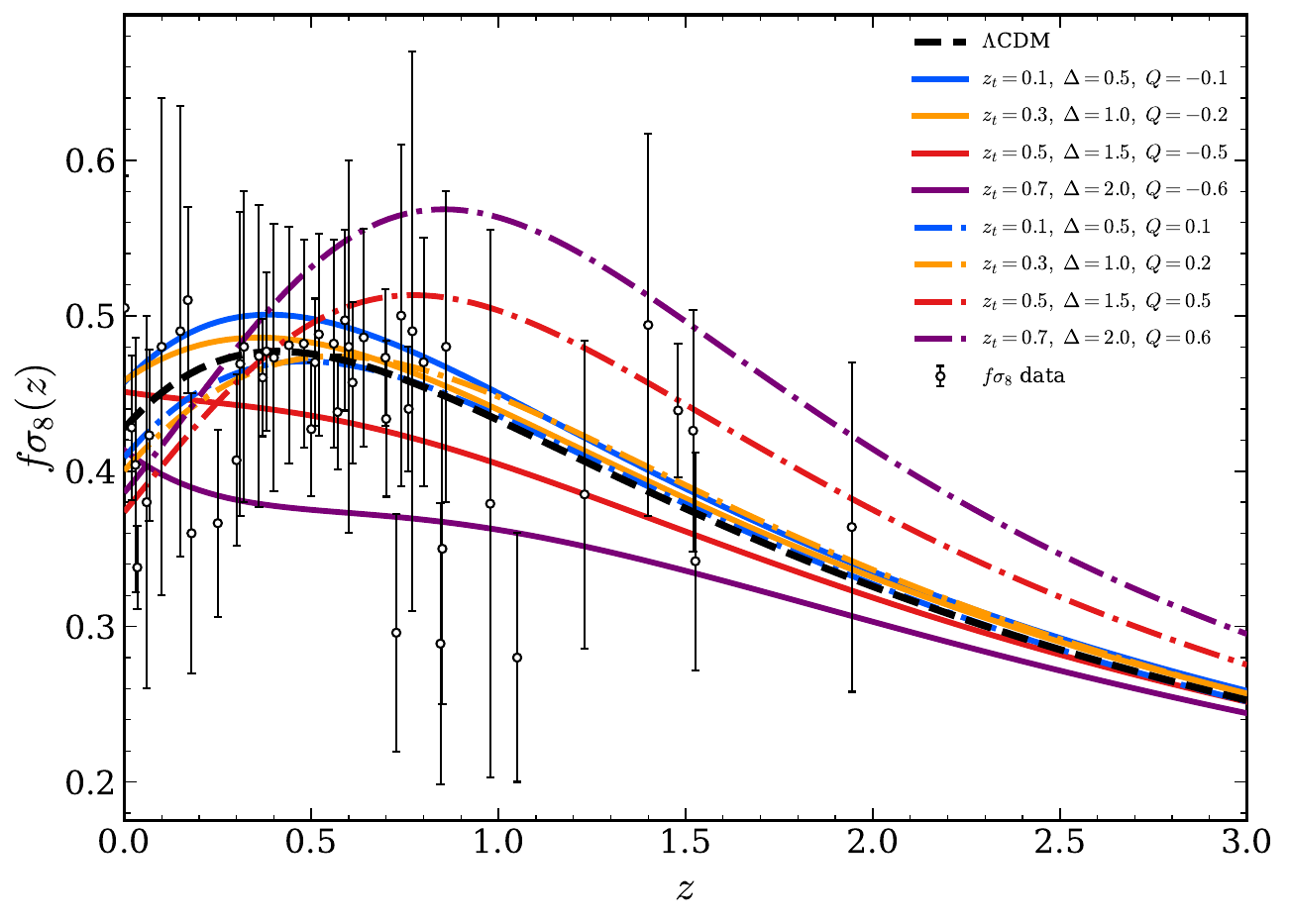}
\caption{Evolution of the growth-rate observable $f\sigma_8(z)$ as a function of redshift $z$, together with the corresponding observational measurements. The black dashed curve represents the $\Lambda$CDM model, while the colored curves show the IMEDE model predictions for several combinations of the parameters $(z_t,\Delta,Q)$, with all other cosmological parameters fixed to their fiducial values. The solid and dash-dotted curves correspond to negative ($Q<0$) and positive ($Q>0$) values of the interaction parameter, respectively}\label{fig_fsigma8}
\end{figure}

\section{Dataset and Methodology}\label{sec_3}
To constrain the parameters of the IMEDE model, we perform an MCMC analysis \cite{lewis2002cosmological,lewis2013efficient,Neal:2005uqf} using the publicly available Bayesian cosmological parameter inference package {\tt Cobaya}\footnote{\url{https://github.com/CobayaSampler/cobaya}} \cite{torrado2021cobaya}. The convergence of the Markov chains is generated using the Gelman--Rubin statistic, requiring all chains to satisfy $R-1<0.01$ before the sampling is considered converged \cite{gelman1992inference}. The resulting posterior distributions are analyzed with the {\tt GetDist}\footnote{\url{https://github.com/cmbant/getdist}} package \cite{lewis2025getdist}, while the theoretical predictions are computed with the Boltzmann solver Code for Anisotropies in the Microwave Background ({\tt CAMB})\footnote{\url{https://github.com/cmbant/CAMB.git}} \cite{lewis2000efficient,howlett2012cmb}.

The baseline cosmological parameter vector is chosen as $\bm{\theta}_{\Lambda\mathrm{CDM}}
= \{\Omega_{\rm cdm},\,\Omega_{\rm b},\,100\,\theta_{\rm MC},\,\ln(10^{10}A_{\rm s}),\,n_{\rm s},\,\tau\}.$ For the IMEDE model, this parameter space is extended by introducing the transition redshift $z_t$, the transition width $\Delta$, and the interaction coupling parameter $Q$, such that $\bm{\theta}_{\rm IMEDE}
= \{\bm{\theta}_{\Lambda\mathrm{CDM}},\,z_t,\,\Delta,\,Q\}.$

To constrain the parameters of the IMEDE model, we consider several combinations of early-and late-time cosmological observations. In particular, we use CamSpec Cosmic Microwave Background likelihood based on the \textit{Planck} PR4, Baryon Acoustic Oscillations, and Type Ia supernova data from Pantheon${+}$, DES-Dovekie, and Union3. In the following, we briefly describe each dataset and its implementation in our analysis.

\begin{itemize}
\item \textbf{Cosmic Microwave Background:} We first consider a combination of Cosmic Microwave Background (CMB) datasets. Our analysis includes the Planck temperature (\texttt{TT}), polarization (\texttt{EE}), and temperature--polarization cross-correlation (\texttt{TE}) power spectra, using the low-$\ell$ \texttt{Commander} and \texttt{simall} likelihoods ($\ell<30$), together with the high-$\ell$ \texttt{CamSpec} likelihood ($\ell\geq30$) from the Planck PR4 (NPIPE) release~\footnote{\url{https://github.com/carronj/planck_PR4_lensing.git}} \cite{Efstathiou2021Detailed,rosenberg2022cmb}. In addition, we include the Planck PR4 CMB lensing likelihood \cite{carron2022cmb,carron2022planck} and the ACT DR6 lensing likelihood~\footnote{\url{https://github.com/ACTCollaboration/act_dr6_lenslike.git}} \cite{madhavacheril2024atacama,qu2024atacama}.

\item \textbf{Type Ia Supernova :} Second, we consider three Type~Ia supernova (SNe~Ia) compilations. We first use the Pantheon$+$ sample\footnote{\url{https://github.com/PantheonPlusSH0ES/DataRelease.git}} \cite{scolnic2022pantheon}, comprising 1,701 light curves from 1,550 SNe~Ia over the redshift range $0.001 \leq z \leq 2.26$. To reduce systematic uncertainties arising from peculiar velocities, we exclude supernovae with $z<0.01$, following the standard Pantheon$+$ analysis \cite{brout2022pantheon}. We then include the DES-Dovekie compilation\footnote{\url{https://github.com/des-science/DES-SN5YR.git}} \cite{DES:2025sig}, which consists of 1,820 photometrically calibrated SNe~Ia spanning the redshift interval $0.02 \leq z \leq 1.14$. Finally, we use the Union3 sample\footnote{\url{https://github.com/rubind/union3_release}} \cite{rubin2025union}, containing 2,087 SNe~Ia covering $0.05 < z < 2.26$. Together, these SNe~Ia compilations provide complementary constraints on the late-time expansion history of the Universe.

\item \textbf{Baryon Acoustic Oscillation :} Finally, we use the Baryon Acoustic Oscillation (BAO) measurements from the Dark Energy Spectroscopic Instrument (DESI) Data Release~2 (DR2)\footnote{\url{https://github.com/CobayaSampler/bao_data.git}} \cite{abdul2025desi}. The dataset includes measurements from multiple tracers, namely the Bright Galaxy Sample (BGS), Luminous Red Galaxies (LRG), Emission Line Galaxies (ELG), Quasars (QSO), and the Lyman-$\alpha$ forest, spanning the redshift range $0.3 \leq z \leq 2.33$. The DESI DR2 BAO likelihood is implemented using the compressed distance measurements $D_M/r_d$, $D_H/r_d$, and $D_V/r_d$, where $D_H(z)=c/H(z)$ is the Hubble distance, $D_M(z)=c\int_0^z dz'/H(z')$ is the transverse comoving distance, $D_V(z)=\left[zD_M^2(z)D_H(z)\right]^{1/3}$ is the volume-averaged distance, and $r_d$ denotes the sound horizon at the baryon drag epoch.
\end{itemize}

In addition to constraining the cosmological parameters, we assess the statistical preference for the IMEDE model over $\Lambda$CDM by comparing their best-fit $\chi^2$ values obtained using \textsc{iminuit}~\cite{dembinski2020scikit}, defining $\Delta\chi^2_{\rm MAP} = \chi^2_{\rm IMEDE} - 
\chi^2_{\Lambda{\rm CDM}}$. The IMEDE model extends $\Lambda$CDM through three additional parameters, $Q$, $z_t$, and $\Delta$. Under the regularity conditions 
of Wilks' theorem~\cite{wilks1938large}, $-\Delta\chi^2_{\rm MAP}$ asymptotically follows a $\chi^2$ distribution with three degrees of freedom. The corresponding Gaussian significance, $N\sigma$, is then used to 
quantify the preference for the interacting dark sector model. We classify the preference as inconclusive ($N\sigma<1$), weak ($1\le N\sigma<2.5$), moderate ($2.5\le N\sigma<5$), strong ($5\le N\sigma<10$), or decisive ($N\sigma\ge10$). A value of $N\sigma=0$ indicates that there is no statistical preference 
for the IMEDE model over $\Lambda$CDM, as the improvement in the best-fit $\chi^2$ is either absent or too small to be statistically significant.

To further assess the statistical preference for the IMEDE model while accounting for the additional free parameters, we use the Akaike Information Criterion (AIC) \cite{liddle2007information} and the Deviance Information Criterion (DIC) \cite{spiegelhalter2002bayesian,liddle2007information}. The AIC is defined as $\mathrm{AIC}=\chi^2_{\min}+2k$, where $\chi^2_{\min}$ is the minimum $\chi^2$ value and $k$ is the total number of free parameters. Unlike AIC, the DIC takes into account the effective number of parameters constrained by the observational data. It is defined as $\mathrm{DIC}=\overline{D}+p_D$, where $\overline{D}$ is the posterior mean of the deviance $D(\theta)=-2\ln\mathcal{L}(\theta)$, 
and $p_D=\overline{D}-D(\overline{\theta})$ is the effective number of parameters. Assuming Gaussian likelihoods, the DIC can be written 
as $\mathrm{DIC}=2\langle\chi^2(\theta)\rangle-
\chi^2(\overline{\theta})$, where $\langle\chi^2(\theta)\rangle$ 
is the mean $\chi^2$ over the posterior samples and $\chi^2(\overline{\theta})$ is the $\chi^2$ value evaluated at the posterior mean of the model parameters. We compare the IMEDE 
model with $\Lambda$CDM by defining 
$\Delta\mathrm{AIC}=\mathrm{AIC}_{\rm IMEDE}-
\mathrm{AIC}_{\Lambda{\rm CDM}}$ and 
$\Delta\mathrm{DIC}=\mathrm{DIC}_{\rm IMEDE}-
\mathrm{DIC}_{\Lambda{\rm CDM}}$. Negative values favour the IMEDE model, while positive values favour $\Lambda$CDM.

We also use the Bayesian model comparison between the IMEDE and $\Lambda$CDM models. The Bayesian evidence, $\mathcal{Z}$, is evaluated using the {\tt MCEvidence}\footnote{\url{https://github.com/yabebalFantaye/MCEvidence.git}} package \cite{heavens2017marginal,heavens2017no}, accessed through the Cobaya interface implemented in the {\tt wgcosmo} repository\footnote{\url{https://github.com/williamgiare/wgcosmo.git}}. The relative performance of the two models is quantified through the logarithmic Bayes factor, $\ln \mathcal{B}_{i,j}
= \ln \mathcal{Z}_{\rm IMEDE} -\ln \mathcal{Z}_{\Lambda{\rm CDM}}.$ The strength of the Bayesian evidence is interpreted according to the revised Jeffreys scale~\cite{kass1995bayes,trotta2008bayes}: $\ln \mathcal{B}_{i,j}<1$ corresponds to  inconclusive evidence, $1\leq\ln \mathcal{B}_{i,j}<2.5$ to weak evidence, $2.5\leq\ln \mathcal{B}_{i,j}<5$ to moderate evidence, $5\leq\ln \mathcal{B}_{i,j}<10$ to strong evidence, and $\ln \mathcal{B}_{i,j}\geq10$ to decisive evidence in favor of the IMEDE model. Conversely, negative values of $\ln \mathcal{B}_{i,j}$ indicate a preference for 
the $\Lambda$CDM model over IMEDE. The priors chosen for the $\Lambda$CDM and IMEDE models are summarized in Table~\ref{tab_1}.

It is important to note that the Bayesian evidence is sensitive to the choice of prior volume~\cite{trotta2008bayes}, particularly for the interaction parameter $Q$ in the IMEDE model. A broader prior range for $Q$ may reduce the Bayesian evidence through the Occam penalty~\cite{mackay1992bayesian}, whereas a narrower, physically motivated prior range may increase it. Therefore, the obtained values of $\ln \mathcal{B}_{i,j}$ depend on the choice of priors and should be interpreted accordingly.

Before constraining the IMEDE model with observational data, we first examine its impact on the Cosmic Microwave Background (CMB) temperature power spectrum, the linear matter power spectrum, and the growth-rate observable $f\sigma_8(z)$. These three observables provide complementary information about the evolution of the 
Universe and help understand how the IMEDE model parameters affect the background expansion and the growth of matter perturbations. The motivation behind this analysis is to understand the physical effects of the IMEDE model parameters $(z_t,\Delta,Q)$ on these observables prior 
to performing the MCMC analysis. In particular, by fixing all other cosmological parameters to their fiducial values and considering both positive and negative values of $Q$ for given combinations of $z_t$ and $\Delta$, we aim to understand how the direction of energy transfer between dark matter and dark energy affects these observables. This analysis also helps identify the scales and redshift ranges that are more sensitive to the IMEDE model parameters.

In Fig.~\ref{fig_1}, we show the CMB temperature power spectrum (left panels) and the linear matter power spectrum (right panels) for several combinations of the IMEDE model parameters $(z_t,\Delta,Q)$. Both positive and negative values of $Q$ are considered. The upper panels show the absolute spectra, while the lower panels display the corresponding fractional differences with respect to the $\Lambda$CDM model. From the left panels, we observe an increase in the low-$\ell$ temperature anisotropies ($\ell\lesssim30$) for larger values of $z_t$ and $\Delta$. For fixed values of $z_t$ and $\Delta$, negative values of $Q$ generally lead to a larger increase in power at low multipoles compared to positive values of $Q$. Interestingly, around the first acoustic peak, positive values of $Q$ lead to an increase in the peak amplitude, while negative values of $Q$ suppress it relative to the $\Lambda$CDM prediction. In addition, small shifts in the positions of the acoustic peaks are observed. This behavior is also evident in the lower-left panel, where the fractional differences with respect to the $\Lambda$CDM model show oscillatory features at higher multipoles, with the magnitude of these deviations depending on the combination of the IMEDE model parameters $(z_t,\Delta,Q)$.

The right panels show the corresponding linear matter power spectrum. Unlike the CMB temperature power spectrum, the impact of the interaction parameter $Q$ is more significant in the linear matter power spectrum. Interestingly, for negative values of $Q$, we observe an increase in the matter power spectrum, while positive values of $Q$ lead to a suppression relative to the $\Lambda$CDM prediction. This behaviour is observed over the entire range of scales considered. For both positive and negative values of $Q$, the departures from the $\Lambda$CDM prediction generally become more significant towards smaller scales (larger $k$). The fractional differences shown in the lower-right panel clearly demonstrate the importance of the direction of energy transfer between dark matter and dark energy in shaping the linear matter power spectrum.

In Fig.~\ref{fig_fsigma8}, we show the evolution of the growth-rate observable $f\sigma_8(z)$ for several combinations 
of the IMEDE model parameters $(z_t,\Delta,Q)$. We also plot the corresponding observational measurements with their error bars, taken from Table~1 of \cite{benisty2021quantifying}. Interestingly, the direction of energy transfer between dark matter and dark energy has a significant impact on the evolution 
of $f\sigma_8(z)$. For larger values of $z_t$ and $\Delta$, negative values of $Q$ lead to a suppression of $f\sigma_8(z)$ over a broad redshift range, while positive values of $Q$ lead to an increase at intermediate and higher redshifts relative to the $\Lambda$CDM prediction. On the other hand, for smaller values of $z_t$ and $\Delta$, the predictions remain relatively close to those of the $\Lambda$CDM model. These results show that the growth-rate observable $f\sigma_8(z)$ provides a complementary probe for constraining the interaction between dark matter and dark energy.

These results show that the IMEDE model has noticeable effects on the CMB temperature power spectrum, the linear matter power spectrum, and the growth-rate observable $f\sigma_8(z)$. In particular, positive and negative values of $Q$ lead to different modifications in these observables with respect to the $\Lambda$CDM predictions. Therefore, these three observables provide complementary probes for constraining the IMEDE model parameters, particularly the interaction parameter $Q$ and the direction of energy transfer between dark matter and dark energy.

{
\renewcommand{\arraystretch}{1}
\begin{table}[t] 
    \centering
    \begin{tabular}{|lll|}
    \hline
    parametrization & parameter & prior\\  
    \hline 
    $\mathbf{\Lambda}$\textbf{CDM} & $\Omega_\mathrm{cdm}h^2$ & $\mathcal{U}[0.001, 0.99]$ \\   
    & $\Omega_\mathrm{b}h^{2}$ & $\mathcal{U}[0.005, 0.1]$ \\
    & $100\theta_\mathrm{MC}$ & $\mathcal{U}[0.5, 10]$ \\
    & $\ln(10^{10} A_\mathrm{s})$ & $\mathcal{U}[1.61, 3.91]$ \\
    & $n_\mathrm{s}$ & $\mathcal{U}[0.8, 1.2]$ \\
    & $\tau$ & $\mathcal{U}[0.01, 0.8]$ \\
    \hline 
    \textbf{IMEDE} & $z_t$ & $\mathcal{U}[0, 1]$ \\
     & $\Delta$ & $\mathcal{U}[0, 3]$ \\
     & $Q$ & $\mathcal{U}[-2, 2]$ \\
    \hline
    \end{tabular}
    \caption{ Parameters and priors used in the analysis. Here $\mathcal{U}[{\rm min, max}]$ denotes a uniform prior over the specified range.}\label{tab_1}
\end{table}
}


\begin{figure}
\centering
\includegraphics[scale=0.32]{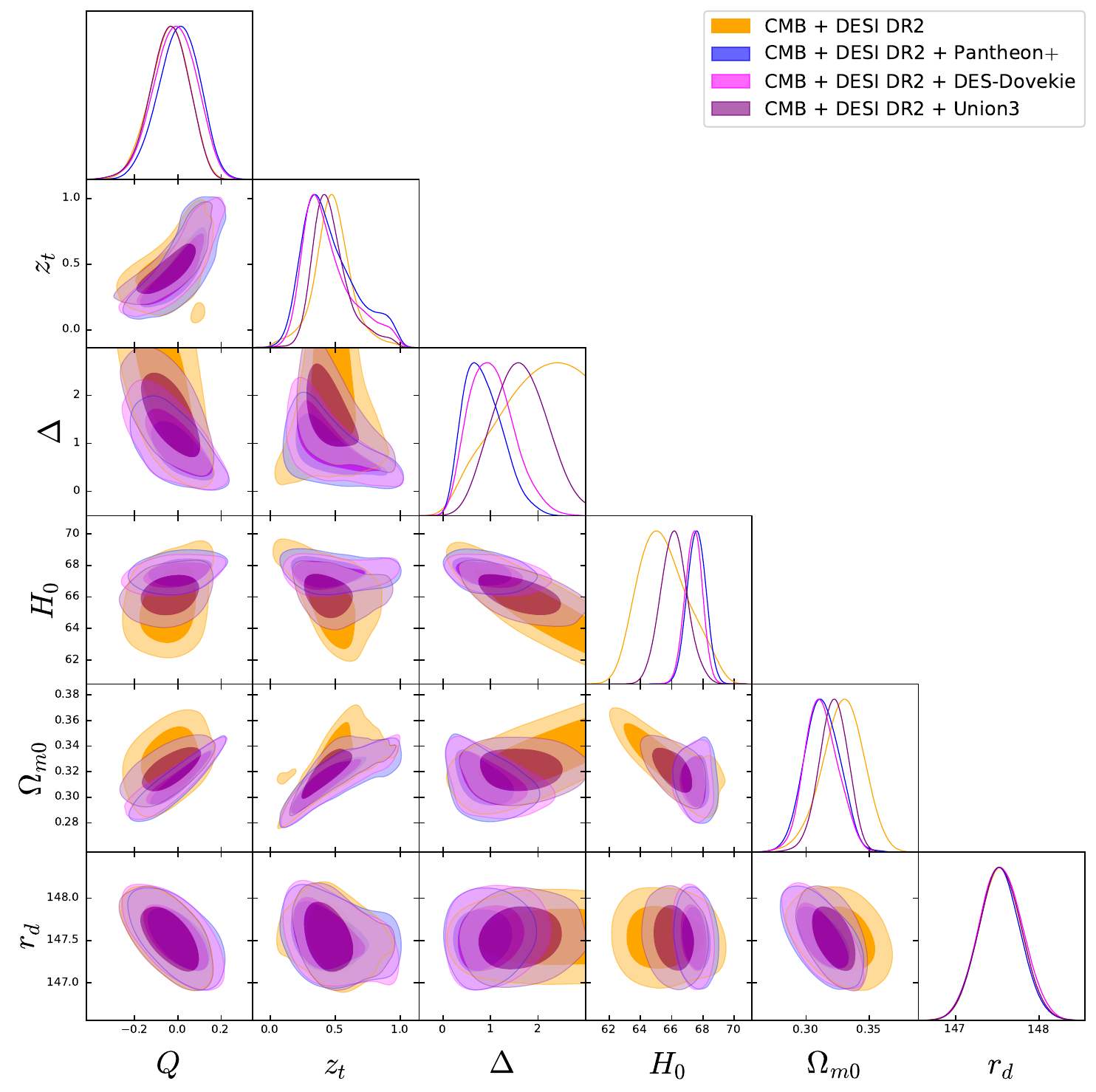}
\caption{Corner plot of the IMEDE model at 68\% ($1\sigma$) and 95\% ($2\sigma$) confidence levels using DESI DR2 combined with CMB and SNe~Ia datasets (Pantheon$+$, DES-Dovekie, and Union3), shown as superimposed contours for the different dataset combinations.}\label{fig_2}
\end{figure}

\begin{figure*}
\centering
\includegraphics[scale=0.30]{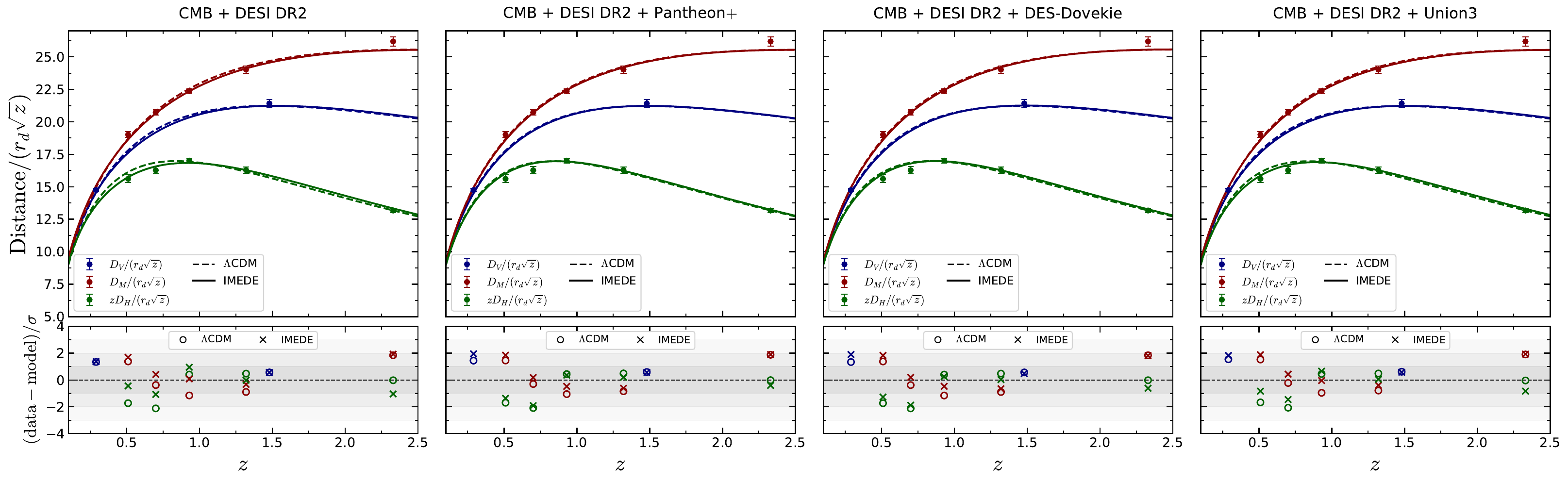}
\caption{BAO distance measurements, $D_M/(r_d\sqrt{z})$, $D_V/(r_d\sqrt{z})$, and $zD_H/(r_d\sqrt{z})$, together with the best-fit predictions of the IMEDE (solid lines) and $\Lambda$CDM (dashed lines) models obtained from DESI DR2 combined with CMB and SNe~Ia datasets (Pantheon$+$, DES-Dovekie, and Union3). The colored points with error bars represent the DESI DR2 BAO observations. The lower panel shows the normalized residuals, $(\mathrm{data}-\mathrm{model})/\sigma$, for both models, while the gray shaded regions correspond to the $\pm1\sigma$ and $\pm2\sigma$ confidence intervals.}\label{fig_3}
\end{figure*}

\begin{figure*}
\centering
\includegraphics[scale=0.42]{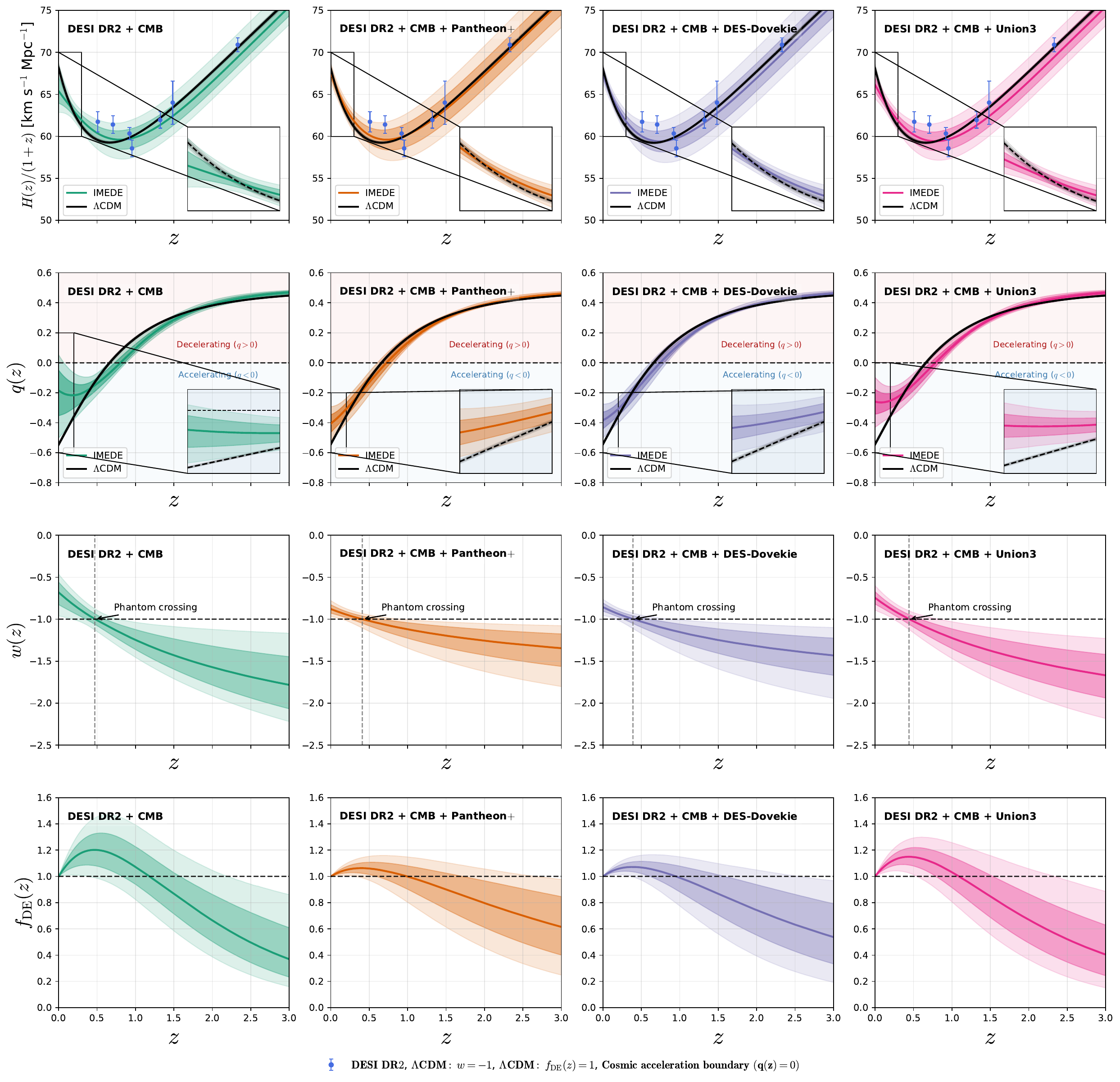}
\caption{Evolution of $H(z)/(1+z)$ (first row), $q(z)$ (second row), $w(z)$ (third row), and $f_{\mathrm{DE}}(z)$ (fourth row) for the IMEDE and $\Lambda$CDM models as functions of $z$. The solid lines represent the mean predictions, while the light and dark shaded regions correspond to the $1\sigma$ and $2\sigma$ confidence intervals, respectively.}\label{fig_4}
\end{figure*}

\begin{table*}
\centering
\resizebox{\textwidth}{!}{%
\begin{tabular}{l@{\hspace{10pt}}c@{\hspace{10pt}}c@{\hspace{10pt}}c@{\hspace{10pt}}c}
\hline
\textbf{Parameters} 
& \textbf{CMB + DESI DR2} 
& \textbf{CMB + DESI DR2 + Pantheon$+$} 
& \textbf{CMB + DESI DR2 + DES-Dovekie} 
& \textbf{CMB + DESI DR2 + Union3} \\
\hline

$\Omega_{\mathrm{b}}h^2$ & $0.02226\pm 0.00014$ & $0.02225\pm 0.00014$ & $0.02225\pm 0.00014$ & $0.02226\pm 0.00014$ \\

$\Omega_{\mathrm{cdm}}h^2$ & $0.1180^{+0.0036}_{-0.0044}$ & $0.1200^{+0.0057}_{-0.0073}$ & $0.1190^{+0.0052}_{-0.0071}$ & $0.1178^{+0.0038}_{-0.0046}$ \\

$100\,\theta_{\mathrm{MC}}$ & $1.04091\pm 0.00037$ & $1.04081\pm 0.00048$ & $1.04086\pm 0.00046$ & $1.04093\pm 0.00038$ \\

$\tau_{\mathrm{reio}}$ & $0.0527\pm 0.0070$ & $0.0552\pm 0.0070$ & $0.0545\pm 0.0070$ & $0.0528\pm 0.0069$ \\

$\ln\bigl(10^{10}A_{\mathrm{s}}\bigr)$ & $3.037\pm 0.013$ & $3.043\pm 0.013$ & $3.041\pm 0.013$ & $3.037\pm 0.013$ \\

$n_{\mathrm{s}}$ & $0.9661\pm 0.0043$ & $0.9659\pm 0.0042$ & $0.9659\pm 0.0044$ & $0.9662\pm 0.0042$ \\

$z_t$ & $0.48\pm 0.15$ & $0.46^{+0.13}_{-0.26}$ & $0.45^{+0.10}_{-0.24}$ & $0.473^{+0.087}_{-0.17}$ \\

$\Delta$ & $> 1.48$ & $0.85^{+0.32}_{-0.50}$ & $1.02^{+0.39}_{-0.55}$ & $1.61\pm 0.56$ \\

$Q$ & $-0.039^{+0.096}_{-0.083}$ & $0.005^{+0.10}_{-0.088}$ & $-0.013\pm 0.099$ & $-0.039^{+0.094}_{-0.083}$ \\

\hline
$H_0\,(\mathrm{km\,s^{-1}\,Mpc^{-1}})$ & $65.5^{+1.3}_{-1.9}$ & $67.59\pm 0.59$ & $67.41\pm 0.55$ & $66.16\pm 0.87$ \\

$\Omega_{\mathrm{m}}$ & $0.329^{+0.018}_{-0.015}$ & $0.313\pm 0.014$ & $0.312^{+0.012}_{-0.014}$ & $0.322\pm 0.012$ \\

$r_d\,(\mathrm{Mpc})$ & $147.53\pm 0.25$ & $147.52\pm 0.25$ & $147.54\pm 0.26$ & $147.53\pm 0.25$ \\

$\sigma_8$ & $0.810^{+0.032}_{-0.041}$ & $0.809^{+0.040}_{-0.050}$ & $0.816\pm 0.046$ & $0.817^{+0.034}_{-0.041}$ \\

$S_8$ 
& $0.847\pm 0.030$
& $0.825^{+0.025}_{-0.033}$
& $0.831^{+0.028}_{-0.035}$
& $0.845^{+0.027}_{-0.031}$ \\

\hline
$\Delta\chi^2_{\min}$ & $-10.09$ & $-10.25$ & $-11.51$ & $-15.15$ \\
$\Delta\mathrm{AIC}$ & $-4.09$ & $-4.25$ & $-5.51$ & $-9.15$ \\
$\Delta\mathrm{DIC}$ & $-5.57$ & $-5.19$ & $-8.00$ & $-12.87$ \\
$N\sigma$ & $2.37$ & $2.40$ & $2.60$ & $3.14$ \\

$\ln B_{\mathrm{IMEDE},\Lambda\mathrm{CDM}}$
& $2.51$
& $2.21$
& $3.10$
& $4.72$\\

\hline
\end{tabular}
}
\caption{This table shows the constraints on the IMEDE parameters, presenting the mean values and their uncertainties at the 68\% ($1\sigma$) confidence level, obtained using DESI DR2 combined with CMB and SNe~Ia datasets (Pantheon$+$, DES-Dovekie, and Union3).}\label{tab_2}
\end{table*}


\begin{sidewaystable}
\begin{center}
\resizebox{\textwidth}{!}{%
\begin{tabular}{lc|ccc|ccc|ccc|ccc}
\hline
\textbf{Distance} & \textbf{Redshift} & \multicolumn{3}{c|}{\textbf{CMB + DESI DR2}} & \multicolumn{3}{c|}{\textbf{CMB + DESI DR2 + Pantheon$+$}} & \multicolumn{3}{c|}{\textbf{CMB + DESI DR2 + DES-Dovekie}} & \multicolumn{3}{c}{\textbf{CMB + DESI DR2 + Union3}} \\
\cline{3-14}
& & \textbf{DESI DR2} & \textbf{IMEDE ($\#\sigma$)} & \textbf{$\Lambda$CDM ($\#\sigma$)} & \textbf{DESI DR2} & \textbf{IMEDE ($\#\sigma$)} & \textbf{$\Lambda$CDM ($\#\sigma$)} & \textbf{DESI DR2} & \textbf{IMEDE ($\#\sigma$)} & \textbf{$\Lambda$CDM ($\#\sigma$)} & \textbf{DESI DR2} & \textbf{IMEDE ($\#\sigma$)} & \textbf{$\Lambda$CDM ($\#\sigma$)} \\
\hline
$D_V(z)/(r_d\sqrt{z})$ & $0.29$ & $14.74 \pm 0.13$ & $+1.37\,\sigma$ & $+1.35\,\sigma$ & $14.74 \pm 0.13$ & $+1.96\,\sigma$ & $+1.45\,\sigma$ & $14.74 \pm 0.13$ & $+1.91\,\sigma$ & $+1.34\,\sigma$ & $14.74 \pm 0.13$ & $+1.83\,\sigma$ & $+1.55\,\sigma$ \\
 & $1.48$ & $21.41 \pm 0.32$ & $+0.57\,\sigma$ & $+0.57\,\sigma$ & $21.41 \pm 0.32$ & $+0.57\,\sigma$ & $+0.60\,\sigma$ & $21.41 \pm 0.32$ & $+0.48\,\sigma$ & $+0.57\,\sigma$ & $21.41 \pm 0.32$ & $+0.58\,\sigma$ & $+0.62\,\sigma$ \\
\hline
$D_M(z)/(r_d\sqrt{z})$ & $0.51$ & $19.02 \pm 0.22$ & $+1.69\,\sigma$ & $+1.39\,\sigma$ & $19.02 \pm 0.22$ & $+1.85\,\sigma$ & $+1.46\,\sigma$ & $19.02 \pm 0.22$ & $+1.84\,\sigma$ & $+1.38\,\sigma$ & $19.02 \pm 0.22$ & $+1.89\,\sigma$ & $+1.53\,\sigma$ \\
 & $0.70$ & $20.74 \pm 0.20$ & $+0.42\,\sigma$ & $-0.38\,\sigma$ & $20.74 \pm 0.20$ & $+0.19\,\sigma$ & $-0.30\,\sigma$ & $20.74 \pm 0.20$ & $+0.20\,\sigma$ & $-0.38\,\sigma$ & $20.74 \pm 0.20$ & $+0.43\,\sigma$ & $-0.22\,\sigma$ \\
 & $0.93$ & $22.37 \pm 0.16$ & $+0.08\,\sigma$ & $-1.15\,\sigma$ & $22.37 \pm 0.16$ & $-0.48\,\sigma$ & $-1.05\,\sigma$ & $22.37 \pm 0.16$ & $-0.47\,\sigma$ & $-1.16\,\sigma$ & $22.37 \pm 0.16$ & $-0.04\,\sigma$ & $-0.96\,\sigma$ \\
 & $1.32$ & $24.02 \pm 0.27$ & $-0.32\,\sigma$ & $-0.89\,\sigma$ & $24.02 \pm 0.27$ & $-0.62\,\sigma$ & $-0.84\,\sigma$ & $24.02 \pm 0.27$ & $-0.65\,\sigma$ & $-0.89\,\sigma$ & $24.02 \pm 0.27$ & $-0.40\,\sigma$ & $-0.79\,\sigma$ \\
 & $2.33$ & $26.19 \pm 0.35$ & $+1.93\,\sigma$ & $+1.85\,\sigma$ & $26.19 \pm 0.35$ & $+1.91\,\sigma$ & $+1.88\,\sigma$ & $26.19 \pm 0.35$ & $+1.82\,\sigma$ & $+1.85\,\sigma$ & $26.19 \pm 0.35$ & $+1.94\,\sigma$ & $+1.91\,\sigma$ \\
\hline
$zD_H(z)/(r_d\sqrt{z})$ & $0.51$ & $15.61 \pm 0.30$ & $-0.44\,\sigma$ & $-1.73\,\sigma$ & $15.61 \pm 0.30$ & $-1.36\,\sigma$ & $-1.70\,\sigma$ & $15.61 \pm 0.30$ & $-1.27\,\sigma$ & $-1.73\,\sigma$ & $15.61 \pm 0.30$ & $-0.84\,\sigma$ & $-1.67\,\sigma$ \\
 & $0.70$ & $16.27 \pm 0.28$ & $-1.07\,\sigma$ & $-2.12\,\sigma$ & $16.27 \pm 0.28$ & $-1.91\,\sigma$ & $-2.09\,\sigma$ & $16.27 \pm 0.28$ & $-1.88\,\sigma$ & $-2.12\,\sigma$ & $16.27 \pm 0.28$ & $-1.46\,\sigma$ & $-2.07\,\sigma$ \\
 & $0.93$ & $17.01 \pm 0.18$ & $+0.95\,\sigma$ & $+0.41\,\sigma$ & $17.01 \pm 0.18$ & $+0.36\,\sigma$ & $+0.44\,\sigma$ & $17.01 \pm 0.18$ & $+0.26\,\sigma$ & $+0.41\,\sigma$ & $17.01 \pm 0.18$ & $+0.66\,\sigma$ & $+0.46\,\sigma$ \\
 & $1.32$ & $16.28 \pm 0.25$ & $-0.01\,\sigma$ & $+0.48\,\sigma$ & $16.28 \pm 0.25$ & $+0.21\,\sigma$ & $+0.49\,\sigma$ & $16.28 \pm 0.25$ & $+0.03\,\sigma$ & $+0.48\,\sigma$ & $16.28 \pm 0.25$ & $+0.05\,\sigma$ & $+0.49\,\sigma$ \\
 & $2.33$ & $13.17 \pm 0.15$ & $-1.04\,\sigma$ & $-0.02\,\sigma$ & $13.17 \pm 0.15$ & $-0.40\,\sigma$ & $-0.01\,\sigma$ & $13.17 \pm 0.15$ & $-0.61\,\sigma$ & $-0.02\,\sigma$ & $13.17 \pm 0.15$ & $-0.83\,\sigma$ & $-0.03\,\sigma$ \\
\hline
\end{tabular}
}
\end{center}
\caption{The DESI DR2 BAO measurements and their corresponding $1\sigma$ observational uncertainties for the three distance observables. For each data point, we present the deviation between the observed value and the best-fit predictions of the IMEDE and $\Lambda$CDM models, expressed in units of the observational uncertainty ($\#\sigma$), for the four dataset combinations under consideration.}\label{tab_3}
\end{sidewaystable}

\section{Results}\label{sec_4}
Fig~\ref{fig_2} shows the marginalized constraints on the cosmological parameters of the IMEDE model obtained from the combined analysis of DESI DR2, CMB, and Type Ia supernova data, including the Pantheon$+$, DES-Dovekie, and Union3 catalogs. The off-diagonal panels present the two-dimensional (2D) posterior contours, showing the correlations between pairs of model parameters. The darker and lighter shaded regions correspond to the 68\% ($1\sigma$) and 95\% ($2\sigma$) confidence levels, respectively. The diagonal panels shows the 1D marginalized posterior distributions for each parameter. The corresponding numerical constraints, given as the mean values with their 68\% ($1\sigma$) uncertainties, are listed in Table~\ref{tab_2} for the different combinations of DESI DR2, CMB, and Type Ia supernova datasets.

It is worth noting that for the CMB + DESI DR2 dataset combination, we obtain only a lower bound of $\Delta>1.48$, while $\Delta$ remains unconstrained from above, with its posterior distribution extending towards the upper prior boundary ($\Delta=3$). However, the inclusion of SNe~Ia data tightens the constraints on $\Delta$ and shifts the posterior peaks away from the upper prior 
boundary, allowing us to obtain both lower and upper bounds on $\Delta$. A possible reason for this behaviour is the limited sensitivity of the CMB + DESI DR2 combination to the evolution of dark energy at very low redshifts. In particular, the lowest-redshift BAO measurement from DESI DR2 is at $z_{\rm eff}=0.295$, while larger values of $\Delta$ can lead to departures from $\Lambda$CDM at lower redshifts. The inclusion of SNe~Ia provides additional measurements of the luminosity distance at low redshifts, helping to break the degeneracies between the parameters describing the late-time expansion history and thus improving the constraints on $\Delta$.

Before moving forward, we discuss the implications of the IMEDE model for the $H_0$ tension. It is important to note that the IMEDE model belongs to the class of interacting dynamical dark energy models, in which both dark energy evolution and its interaction with dark matter mainly affect the expansion history of the Universe at late times. Consequently, the early-Universe physics remains nearly unchanged, and hence the sound horizon at the drag epoch, $r_d$, also remains nearly unchanged. The constrained values of $r_d$ for all dataset combinations remain close to the Planck $\Lambda$CDM prediction, $r_d=147.21\pm0.23\,\mathrm{Mpc}$~\cite{aghanim2020planck}, with deviations of $0.94\sigma$, $0.91\sigma$, $0.95\sigma$, and $0.94\sigma$ for CMB + DESI DR2, CMB + DESI DR2 + Pantheon$+$, CMB + DESI DR2 + DES-Dovekie, and CMB + DESI DR2 + Union3, respectively.

Since the value of $r_d$ is determined by pre-recombination physics, late-time modifications to the expansion history cannot substantially increase $H_0$ without introducing inconsistencies with the observed BAO angular 
scale~\cite{vagnozzi2023seven,jedamzik2021reducing}. In general, a higher value of $H_0$, closer to the local measurement reported by the SH0ES Collaboration, typically requires a corresponding reduction in $r_d$ of approximately $7\%$~\cite{knox2020hubble}.

Now, in our analysis, we compare the constrained values of $H_0$ in the IMEDE model with the local measurements reported by the SH0ES Collaboration~\cite{riess2022comprehensive} and the H0DN Collaboration~\cite{h0dn2026local}. With respect to the SH0ES measurement, we find deviations of $4.53\sigma$, $4.56\sigma$, $4.79\sigma$, and $5.07\sigma$ for CMB + DESI DR2, CMB + DESI DR2 + Pantheon$+$, CMB + DESI DR2 + DES-Dovekie, 
and CMB + DESI DR2 + Union3, respectively. These deviations increase to $5.22\sigma$, $5.90\sigma$, $6.22\sigma$, and $6.17\sigma$, respectively, when compared with the H0DN measurement. Thus, the $H_0$ tension remains unresolved within the IMEDE model for all dataset combinations.

One can observe that for the CMB + DESI DR2 combination, the mean value of $H_0$ is lower than those obtained after the inclusion of SNe~Ia data. This can be understood from the negative correlation between the dark energy EoS and $H_0$. In particular, the mean value of the present-day dark energy EoS for the CMB + DESI DR2 combination is $w_{\mathrm{de},0}=-0.692$, which shifts towards more negative values of $-0.878$, $-0.857$, and $-0.747$ after the inclusion of Pantheon$+$, DES-Dovekie, and Union3, respectively. These shifts are accompanied by an increase in the mean value of $H_0$, with the largest increase observed for Pantheon$+$, followed by DES-Dovekie and Union3. Nevertheless, the preference for a quintessence-like EoS at late times, together with the nearly unchanged value of $r_d$, explains why the IMEDE model is unable to solve the $H_0$ tension.

We would also like to point out that several attempts have been made to resolve the $H_0$ tension by modifying the expansion history of the Universe at early times, between $z\sim10^4$ and $z\sim10^3$~\cite{poulin2019early}. Such modifications can reduce the value of $r_d$, thereby allowing for higher values of $H_0$. However, these modifications typically require a higher physical matter density, as is the case in Early Dark Energy (EDE) models. Although EDE can provide a good fit to BAO + CMB observations and reduce the $H_0$ tension, it can face difficulties in fitting SNe~Ia data and further worsen the $S_8$ tension~\cite{chaussidon2025early}.

Another well-known tension in modern cosmology is the $S_8$ tension, where $S_8\equiv\sigma_8(\Omega_m/0.3)^{0.5}$ quantifies the amplitude of matter density fluctuations~\cite{di2021cosmology}. Recent weak-lensing surveys, including the Dark Energy Survey (DES)~Y6 ($S_8=0.794^{+0.009}_{-0.012}$)~\cite{DES:2026fyc}, 
the Kilo-Degree Survey (KiDS)-Legacy (Shear) ($S_8=0.815^{+0.016}_{-0.021}$)~\cite{wright2025kids}, and several others~\cite{pantos2026status}, prefer lower values of $S_8$ than the combined Planck + ACT + SPT constraint, $S_8=0.836^{+0.012}_{-0.013}$~\cite{DES:2026fyc}.

Regarding our analysis, we would like to point out that the constraints on $S_8$ depend on the underlying cosmological model. Therefore, to properly assess whether the IMEDE model can resolve the $S_8$ tension, one should compare the constraints obtained independently from CMB and weak-lensing observations within the same cosmological model, accounting for any shared external datasets. We leave such a detailed investigation for future work. In the present analysis, we simply compare the constrained values of $S_8$ obtained within the IMEDE model with the corresponding values obtained within the $\Lambda$CDM model for the same dataset combinations.

For the CMB + DESI DR2 combination, we obtain $S_8=0.847\pm0.030$ in the IMEDE model, compared with $0.8136\pm0.0067$ in $\Lambda$CDM. With the inclusion of Pantheon$^{+}$, DES-Dovekie, and Union3, we obtain $S_8=0.825^{+0.025}_{-0.033}$, $0.831^{+0.028}_{-0.035}$, 
and $0.845^{+0.027}_{-0.031}$, respectively, in the IMEDE model, compared with $0.8100^{+0.0044}_{-0.0050}$, $0.8160\pm0.0066$, and $0.8153\pm0.0069$ in $\Lambda$CDM. Thus, for all four dataset combinations, the IMEDE model shows higher mean values of $S_8$ with considerably larger uncertainties than $\Lambda$CDM. One can also observe that the IMEDE model prefers higher mean values of $\Omega_m$ than $\Lambda$CDM, while the mean values of $\sigma_8$ remain quite similar in both models. This suggests that the systematically higher values of $S_8$ 
in the IMEDE model are mainly associated with the higher 
values of $\Omega_m$ rather than a significant increase in $\sigma_8$.

We now examine the constraints on the interaction parameter, $Q$. Using the CMB + DESI DR2 dataset combination, we find that the constrained value of $Q$ shows a deviation of $0.41\sigma$ from zero. The inclusion of the Pantheon$+$, DES-Dovekie, and Union3 Type Ia supernova compilations results in deviations of $0.06\sigma$, $0.13\sigma$, and $0.41\sigma$, respectively. Interestingly, the negative mean values of $Q$ obtained for the CMB + DESI DR2, CMB + DESI DR2 + DES-Dovekie, and CMB + DESI DR2 + Union3 dataset combinations suggest an energy transfer from dark matter to dark energy, whereas the inclusion of Pantheon$+$ results in a positive mean value of $Q$, suggesting the opposite direction of energy transfer. However, $Q$ remains consistent with zero within $1\sigma$ across all dataset combinations, indicating that the current cosmological observations do not provide statistically significant evidence for an interaction between dark matter and dark energy or favour a particular direction of energy  transfer.

We now discuss the constraints on the model parameters of the IMEDE model, $\Delta$ and $z_t$, which describe the amplitude of dark energy evolution and the redshift of phantom-divide crossing, respectively. We find that all dataset combinations favour positive values of $\Delta$, suggesting a preference for Quintom-B behaviour~\cite{Cai:2025mas,Goh:2025upc}, where the dark energy EoS evolves from the phantom regime in the past to the quintessence regime at the present epoch. For the CMB + DESI DR2 combination, we obtain $\Delta>1.48$, showing a strong departure from the cosmological constant. The inclusion of Pantheon$+$ and DES-Dovekie reduces the preferred values of $\Delta$ to $0.85^{+0.32}_{-0.50}$ and $1.02^{+0.39}_{-0.55}$, respectively, suggesting a milder evolution of dark energy. However, the inclusion of Union3 still favours a relatively strong evolution of dark energy, with $\Delta=1.61\pm0.56$.

Interestingly, although the constraints on $\Delta$ vary across the different dataset combinations, the mean values of $z_t$ remain quite similar, lying in the range $z_t\simeq0.45$-$0.48$. This suggests that the preferred redshift at which dark energy crosses the phantom divide is relatively insensitive to the choice of SNe~Ia sample. Physically, for $\Delta>0$, this is also the redshift at which the dark energy density reaches its maximum, after which it gradually decreases towards the present epoch. These findings suggest that different SNe~Ia samples mainly affect how strongly dark energy evolves, rather than when it crosses the phantom divide. This behaviour can also be seen from the reconstructed evolution of the dark energy EoS, which we discuss later in this subsection.

From a statistical perspective, we first examine the improvement in the best-fit $\chi^2$ values for the IMEDE model relative to $\Lambda$CDM. For the CMB + DESI DR2 and CMB + DESI DR2 + Pantheon$+$ dataset combinations, we obtain $\Delta\chi^2_{\min}=-10.09$ and $-10.25$, corresponding to Gaussian significances of $N\sigma=2.37$ and $2.40$, respectively. According to our adopted classification, these results indicate a weak statistical preference for the IMEDE model over $\Lambda$CDM. For the CMB + DESI DR2 + DES-Dovekie and CMB + DESI DR2 + Union3 dataset combinations, we obtain $\Delta\chi^2_{\min}=-11.51$ and $-15.15$, corresponding to $N\sigma=2.60$ and $3.14$, respectively, indicating a moderate statistical preference for the IMEDE model over $\Lambda$CDM.

To further examine whether the improvement in the fit justifies the inclusion of three additional free parameters, we consider $\Delta\mathrm{AIC}$ and $\Delta\mathrm{DIC}$. For the CMB + DESI DR2, CMB + DESI DR2 + Pantheon$+$, CMB + DESI DR2 + DES-Dovekie, and CMB + DESI DR2 + Union3 dataset combinations, we obtain $\Delta\mathrm{AIC}=-4.09$, $-4.25$, $-5.51$, and $-9.15$, respectively, while the corresponding $\Delta\mathrm{DIC}$ values are $-5.57$, $-5.19$, $-8.00$, and $-12.87$. Interestingly, both information criteria favour the IMEDE model over $\Lambda$CDM across all dataset combinations, even after accounting for the additional model parameters. The strongest preference is observed for the CMB + DESI DR2 + Union3 dataset combination. Compared to the non-interacting MEDE model~\cite{Li:2026hwq}, which provides $\Delta\mathrm{DIC}=-6.53$, $-9.29$, and $-11.36$ for the CMB + DESI DR2, CMB + DESI DR2 + Pantheon$+$, and CMB + DESI DR2 + DES-Dovekie dataset combinations, respectively, the IMEDE model shows less negative $\Delta\mathrm{DIC}$ values for the same dataset combinations, suggesting that the additional interaction parameter $Q$ is penalized rather than favoured by the data.

Finally, we examine the Bayesian evidence for the IMEDE model relative to $\Lambda$CDM. The logarithmic Bayes factors are $\ln\mathcal{B}_{{\rm IMEDE},\Lambda{\rm CDM}} =2.51$, $2.21$, $3.10$, and $4.72$ for the CMB + DESI DR2, CMB + DESI DR2 + Pantheon$+$, CMB + DESI DR2 + DES-Dovekie, and CMB + DESI DR2 + Union3 dataset combinations, respectively. These results provide Bayesian evidence in favour of the IMEDE model over $\Lambda$CDM, with the strongest evidence obtained for the CMB + DESI DR2 + Union3 dataset combination. Overall, the information criteria and Bayesian model comparison show a consistent preference for the IMEDE model over $\Lambda$CDM across all the considered dataset combinations.

We now compare the best-fit predictions of the IMEDE and $\Lambda$CDM models with the DESI DR2 BAO distance measurements for all four dataset combinations. The corresponding deviations from the observed values, expressed in units of the observational uncertainties, are summarized in Table~\ref{tab_3}, while the residuals are shown in the upper panels of Fig.~\ref{fig_3}. For this comparison, we consider the scaled BAO distance observables $D_V(z)/(r_d\sqrt{z})$, $D_M(z)/(r_d\sqrt{z})$, and $zD_H(z)/(r_d\sqrt{z})$, covering the redshift range $0.29\leq z\leq2.33$.

Overall, both cosmological models provide a good description of the DESI DR2 BAO measurements. However, the IMEDE model shows better agreement with several radial and transverse distance measurements at intermediate redshifts. In particular, for the radial distance measurement at $z=0.51$, the deviation decreases from $1.73\sigma$ in $\Lambda$CDM to $0.44\sigma$ in the IMEDE model for the CMB + DESI DR2 combination. With the inclusion of Pantheon$+$, DES-Dovekie, and Union3, the corresponding deviations in the IMEDE model are $1.36\sigma$, $1.27\sigma$, and $0.84\sigma$, respectively, which are still smaller than those obtained in $\Lambda$CDM. A similar behaviour is observed at $z=0.70$, where the deviation decreases from $2.12\sigma$ in $\Lambda$CDM to $1.07\sigma$ in the IMEDE model 
for the CMB + DESI DR2 combination. Although the improvement becomes smaller after including SNe~Ia data, the IMEDE model continues to show better agreement with this BAO measurement than $\Lambda$CDM.

For the transverse comoving distance measurements, the most notable improvement is observed at $z=0.93$. For the CMB + DESI DR2 combination, the deviation decreases from $1.15\sigma$ in $\Lambda$CDM to $0.08\sigma$ in the IMEDE model. The inclusion of Pantheon$+$, DES-Dovekie, and Union3 also shows better agreement with this measurement, with deviations of $0.48\sigma$, $0.47\sigma$, and $0.04\sigma$, respectively. Furthermore, both the transverse and radial distance measurements at $z=1.32$ are consistently better described by the IMEDE model across all four dataset combinations.

However, the improvement is not observed for all BAO measurements. For instance, the volume-averaged distance at $z=0.29$ and the transverse comoving distance at $z=0.51$ show larger deviations in the IMEDE model than in $\Lambda$CDM. Similarly, at $z=2.33$, the transverse comoving distance is described at nearly the same level by both models, whereas the radial distance measurement shows better agreement with $\Lambda$CDM.

Overall, we find that the improvement in the IMEDE model is mainly associated with the BAO distance measurements in the intermediate redshift range $0.51\leq z\leq1.32$. Interestingly, this redshift range lies close to and above the preferred phantom-crossing redshift of $z_t\simeq0.45$-$0.48$, where the dynamical evolution of dark energy modifies the expansion history relative to $\Lambda$CDM. These results suggest that the additional freedom in the IMEDE model allows for a better description of several 
intermediate-redshift BAO measurements, although it does not improve the agreement with every individual data point.

In Fig~\ref{fig_4}, we show the reconstructed evolution of $H(z)/(1+z)$ (first row), $q(z)$ (second row), $w(z)$ (third row), and $f_{\mathrm{DE}}(z)$ (fourth row) as functions of redshift for the IMEDE and $\Lambda$CDM models. In each panel, the solid curves denote the mean reconstructed evolution, whereas the darker and lighter shaded regions correspond to the $1\sigma$ and $2\sigma$ confidence intervals, respectively. The first row compares the evolution of $H(z)/(1+z)$ predicted by the IMEDE and $\Lambda$CDM models. For the CMB + DESI DR2 dataset, the IMEDE model predicts values that are slightly lower than those of the $\Lambda$CDM model over the intermediate redshift range. After including the Pantheon$+$, DES-Dovekie, and Union3 supernova samples, the predictions of the two models become similar, with only small residual differences that are most clearly visible in the zoom-in panels.

The second row shows the evolution of the deceleration parameter, $q(z)$, for the IMEDE and $\Lambda$CDM models. Both models show a transition from a decelerating ($q>0$) to an accelerating ($q<0$) Universe. For the IMEDE model, we obtain the present-day deceleration parameter $q_0=-0.200^{+0.191}_{-0.121}$, 
$-0.405^{+0.058}_{-0.057}$, $-0.384^{+0.057}_{-0.055}$, and $-0.261^{+0.085}_{-0.084}$ for CMB + DESI DR2, CMB + DESI DR2 + Pantheon$^{+}$, CMB + DESI DR2 + DES-Dovekie, and CMB + DESI DR2 + Union3, respectively. Compared to $\Lambda$CDM, for which $q_0\simeq-0.54$ across all four dataset combinations, the IMEDE 
model shows less negative values of $q_0$, indicating a weaker present-day cosmic acceleration. Furthermore, the transition from decelerated to accelerated expansion occurs at $z_{\rm tr}=0.791^{+0.085}_{-0.036}$, $0.717^{+0.073}_{-0.055}$, $0.734^{+0.078}_{-0.048}$, and $0.776^{+0.072}_{-0.038}$, respectively. These mean values are systematically higher than those obtained in $\Lambda$CDM ($z_{\rm tr}\simeq0.66$), suggesting an earlier onset of cosmic acceleration in the IMEDE model, despite its weaker acceleration at the present epoch.

The third row presents the reconstructed evolution of the dark energy EoS, $w(z)$, for the IMEDE model, while the $\Lambda$CDM model corresponds to the constant value $w=-1$. For all four dataset combinations, the reconstructed EoS shows a transition from the phantom regime ($w<-1$) at higher redshifts to the quintessence regime ($w>-1$) at lower redshifts, crossing the phantom divide, $w=-1$, at $z_{\rm cross}=0.480^{+0.133}_{-0.130}$, $0.463^{+0.125}_{-0.257}$,  $0.450^{+0.102}_{-0.236}$, and $0.473^{+0.087}_{-0.166}$ for CMB + DESI DR2, 
CMB + DESI DR2 + Pantheon$^{+}$, CMB + DESI DR2 + DES-Dovekie, and CMB + DESI DR2 + Union3, respectively. This behaviour is characteristic of a Quintom-B dark energy scenario.

The fourth row shows the corresponding evolution of the normalized dark energy density, $f_{\mathrm{DE}}(z)$. While the $\Lambda$CDM model predicts a constant value, $f_{\mathrm{DE}}(z)=1$, the IMEDE model satisfies $f_{\mathrm{DE}}(0)=1$ at the present epoch for all dataset combinations. As the redshift increases, $f_{\mathrm{DE}}(z)$ initially shows a mild enhancement above unity before decreasing below the $\Lambda$CDM prediction, reflecting the dynamical evolution of dark energy in the IMEDE model.

\section{Conclusions}\label{sec_5}
In this work, we have presented a comprehensive cosmological implications of the Interacting Metastable Emergent Dark Energy model using the DESI DR2 baryon acoustic oscillation measurements combined with Planck PR4 CMB observations and three different Type Ia supernova catalogs. Our primary objective was to investigate whether current cosmological observations support an interacting metastable emergent dark energy scenario and to examine whether these observations favour an interaction between dark matter and 
dark energy.

Our statistical analysis consistently favours the IMEDE model over the standard $\Lambda$CDM cosmology for all dataset combinations considered. The improvement in the best-fit $\chi^2$ corresponds to Gaussian significances of $2.37\sigma$, $2.40\sigma$, $2.60\sigma$, and $3.14\sigma$ for CMB + DESI DR2, CMB + DESI DR2 + Pantheon$+$, CMB + DESI DR2 + DES-Dovekie, and CMB + DESI DR2 + Union3, respectively. Furthermore, both AIC and DIC favour the IMEDE model over $\Lambda$CDM, even after accounting for the three additional free parameters. The Bayesian model comparison also supports this result, with logarithmic Bayes factors ranging from $2.21$ to $4.72$. Among all dataset combinations, the strongest statistical preference for the IMEDE model is obtained with the inclusion of Union3.

Regarding the DESI DR2 BAO measurements, 
we find that the IMEDE model provides better agreement with several distance measurements in the intermediate redshift range $0.51\leq z\leq1.32$. In particular, the largest improvements are observed for the radial distance measurements at $z=0.51$ and $z=0.70$, and the transverse comoving distance measurement at $z=0.93$. However, the improvement is not observed for all BAO measurements, with some measurements showing better agreement with $\Lambda$CDM.

Regarding the interaction parameter $Q$, 
we find that its constrained values remain consistent with zero within $1\sigma$ for all dataset combinations. Thus, current cosmological observations do not provide statistically significant evidence for an interaction between dark matter and dark energy or favour a particular direction of energy transfer. For the model parameter $\Delta$, the CMB + DESI DR2 combination provides only a lower bound of $\Delta>1.48$, while the inclusion of SNe~Ia observations allows us to obtain both lower and upper bounds on $\Delta$.

The reconstructed expansion history also reveals several distinctive features of the IMEDE scenario. The dark energy EoS undergoes a transition from a phantom phase  at earlier times to a quintessence phase at recent epochs, crossing the phantom divide at $z_{\rm cross}\simeq0.45$-$0.48$. This Quintom-B behaviour naturally emerges from the Interacting Metastable Emergent Dark Energy framework for $\Delta>0$ and is accompanied by a smooth evolution of the dark energy density without introducing any significant modification to the early-Universe physics. Furthermore, the reconstructed evolution of the deceleration parameter suggests an earlier onset of cosmic acceleration in the IMEDE model, despite a weaker cosmic acceleration at the present epoch compared with $\Lambda$CDM.

Despite these results, the $H_0$ tension remains unresolved within the IMEDE model. Since the model mainly modifies the late-time expansion history of the Universe, the sound horizon at the drag epoch remains nearly unchanged. Consequently, the constrained values of $H_0$ remain in tension with the local measurements, with deviations ranging from $4.53\sigma$ to $5.07\sigma$ with respect to SH0ES and from $5.22\sigma$ to $6.22\sigma$ with respect to H0DN.

Regarding the $S_8$ tension, we find that the IMEDE model shows higher mean values of $S_8$ with considerably larger uncertainties than $\Lambda$CDM for all dataset combinations. However, since the constraints on $S_8$ are model-dependent, a proper assessment of the $S_8$ tension requires independent constraints from CMB and weak-lensing observations within the same cosmological model, accounting for any shared external datasets. We leave such an investigation for future work.

Overall, our results show that the IMEDE model provides a statistically well-motivated extension of the standard cosmological model and offers a good description of the DESI DR2 observations. Although current observations show a preference for dynamical dark energy characterized by a phantom-divide crossing from the phantom regime in the past to the quintessence regime at the present epoch (Quintom-B behavior), they do not provide statistical evidence for a non-zero interaction between dark matter and dark energy or a preferred direction of energy transfer.

Forthcoming DESI DR3 observations and future surveys such as Euclid, the Legacy Survey of Space and Time (LSST) at the Vera C. Rubin Observatory, and the Nancy Grace Roman Space Telescope could provide important tests of a dynamical and interacting dark sector beyond the standard $\Lambda$CDM paradigm. Finally, we emphasize that the IMEDE parameterization represents one of many phenomenological toy models that can be useful for exploring potential departures from $\Lambda$CDM in light of current and upcoming cosmological observations.

\section*{Acknowledgements}
SC acknowledges the Istituto Nazionale di Fisica Nucleare (INFN) Sez. di Napoli,  Iniziative Specifiche QGSKY and MoonLight-2  and the Istituto Nazionale di Alta Matematica (INdAM), gruppo GNFM, for the support. This paper is based upon work from COST Action CA21136 -- Addressing observational tensions in cosmology with systematics and fundamental physics (CosmoVerse), supported by COST (European Cooperation in Science and Technology). This research was funded by the National Natural Science Foundation of China (NSFC) under Grant No. U2541210 and 12505238.

\section*{Data Availability}
All datasets used in this work are publicly available, and the corresponding data sources have been appropriately cited in the manuscript. The modified version of the \texttt{CAMB} code developed for the implementation of the model, together with the MCMC chains generated in this analysis, will be made available by the authors upon reasonable request.

\bibliographystyle{elsarticle-num}
\bibliography{mybib.bib}

@article{Giare:2024smz,
    author = "Giar{\`e}, William and Sabogal, Miguel A. and Nunes, Rafael C. and Di Valentino, Eleonora",
    title = "{Interacting Dark Energy after DESI Baryon Acoustic Oscillation Measurements}",
    journal = "Phys. Rev. Lett.",
    volume = "133",
    number = "25",
    pages = "251003",
    year = "2024"
}

@article{trotta2008bayes,
  title={Bayes in the sky: Bayesian inference and model selection in cosmology},
  author={Trotta, Roberto},
  journal={Contemporary Physics},
  volume={49},
  number={2},
  pages={71--104},
  year={2008},
  publisher={Taylor \& Francis}
}

@article{spiegelhalter2002bayesian,
  title={Bayesian measures of model complexity and fit},
  author={Spiegelhalter, David J and Best, Nicola G and Carlin, Bradley P and Van Der Linde, Angelika},
  journal={Journal of the royal statistical society: Series b (statistical methodology)},
  volume={64},
  number={4},
  pages={583--639},
  year={2002},
  publisher={Wiley Online Library}
}

@article{liddle2007information,
  title={Information criteria for astrophysical model selection},
  author={Liddle, Andrew R},
  journal={Monthly Notices of the Royal Astronomical Society: Letters},
  volume={377},
  number={1},
  pages={L74--L78},
  year={2007},
  publisher={Blackwell Science Ltd, Oxford, UK}
}

@article{Goh:2025upc,
    author = "Goh, L. W. K. and Taylor, A. N.",
    title = "{Phantom crossing with quintom models}",
    journal = "Mon. Not. Roy. Astron. Soc.",
    volume = "544",
    number = "4",
    pages = "3142--3157",
    year = "2025"
}

@article{fang2008crossing,
  title={Crossing the phantom divide with parametrized post-Friedmann dark energy},
  author={Fang, Wenjuan and Hu, Wayne and Lewis, Antony},
  journal={Physical Review D—Particles, Fields, Gravitation, and Cosmology},
  volume={78},
  number={8},
  pages={087303},
  year={2008},
  publisher={APS}
}

@article{Clemson:2011an,
    author = "Clemson, Timothy and Koyama, Kazuya and Zhao, Gong-Bo and Maartens, Roy and Valiviita, Jussi",
    title = "{Interacting Dark Energy -- constraints and degeneracies}",
    journal = "Phys. Rev. D",
    volume = "85",
    pages = "043007",
    year = "2012"
}

@article{Li:2014eha,
    author = "Li, Yun-He and Zhang, Jing-Fei and Zhang, Xin",
    title = "{Parametrized Post-Friedmann Framework for Interacting Dark Energy}",
    journal = "Phys. Rev. D",
    volume = "90",
    number = "6",
    pages = "063005",
    year = "2014"
}

@article{Xia:2016vnp,
    author = "Xia, Dong-Mei and Wang, Sai",
    title = "{Constraining interacting dark energy models with latest cosmological observations}",
    journal = "Mon. Not. Roy. Astron. Soc.",
    volume = "463",
    number = "1",
    pages = "952--956",
    year = "2016"
}

@article{Clifton:2011jh,
    author = "Clifton, Timothy and Ferreira, Pedro G. and Padilla, Antonio and Skordis, Constantinos",
    title = "{Modified Gravity and Cosmology}",
    journal = "Phys. Rept.",
    volume = "513",
    pages = "1--189",
    year = "2012"
}

@article{Dolgov:2003px,
    author = "Dolgov, A. D. and Kawasaki, Masahiro",
    title = "{Can modified gravity explain accelerated cosmic expansion?}",
    journal = "Phys. Lett. B",
    volume = "573",
    pages = "1--4",
    year = "2003"
}

@article{KumarSharma:2022qdf,
    author = "Kumar Sharma, Vipin and Verma, Murli Manohar",
    title = "{Unified $f(R)$ gravity at local scales}",
    journal = "Eur. Phys. J. C",
    volume = "82",
    number = "5",
    pages = "400",
    year = "2022"
}

@article{DeFelice:2010aj,
    author = "De Felice, Antonio and Tsujikawa, Shinji",
    title = "{f(R) theories}",
    journal = "Living Rev. Rel.",
    volume = "13",
    pages = "3",
    year = "2010"
}

@article{Tsujikawa:2007xu,
    author = "Tsujikawa, Shinji",
    title = "{Observational signatures of $f(R)$ dark energy models that satisfy cosmological and local gravity constraints}",
    journal = "Phys. Rev. D",
    volume = "77",
    pages = "023507",
    year = "2008"
}

@article{Sharma:2019yix,
    author = "Sharma, Vipin Kumar and Yadav, Bal Krishna and Verma, Murli Manohar",
    title = "{Extended galactic rotational velocity profiles in $f(R)$ gravity background}",
    journal = "Eur. Phys. J. C",
    volume = "80",
    number = "7",
    pages = "619",
    year = "2020"
}

@article{di2021realm,
  title={In the realm of the Hubble tension—a review of solutions},
  author={Di Valentino, Eleonora and Mena, Olga and Pan, Supriya and Visinelli, Luca and Yang, Weiqiang and Melchiorri, Alessandro and Mota, David F and Riess, Adam G and Silk, Joseph},
  journal={Classical and Quantum Gravity},
  volume={38},
  number={15},
  pages={153001},
  year={2021},
  publisher={IOP Publishing}
}

@misc{DES:2026zjp,
    author = "Sanchez-Cid, D. and others",
    collaboration = "DES",
    title = "{Dark Energy Survey Year 6 Results: Weak Lensing and Galaxy Clustering Cosmological Analysis Framework}",
    eprint = "2601.14859",
    archivePrefix = "arXiv",
    primaryClass = "astro-ph.CO",
    reportNumber = "FERMILAB-PUB-26-0035-PPD",
    month = "1",
    year = "2026"
}

@article{di2025cosmoverse,
  title={The CosmoVerse White Paper: Addressing observational tensions in cosmology with systematics and fundamental physics},
  author={Di Valentino, Eleonora and Said, Jackson Levi and Riess, Adam and Pollo, Agnieszka and Poulin, Vivian and G{\'o}mez-Valent, Adri{\`a} and Weltman, Amanda and Palmese, Antonella and Huang, Caroline D and van de Bruck, Carsten and others},
  journal={Physics of the Dark Universe},
  volume={49},
  pages={101965},
  year={2025},
  publisher={Elsevier}
}

@article{verde2019tensions,
  title={Tensions between the early and late Universe},
  author={Verde, Licia and Treu, Tommaso and Riess, Adam G},
  journal={Nature Astronomy},
  volume={3},
  number={10},
  pages={891--895},
  year={2019},
  publisher={Nature Publishing Group UK London}
}

@article{Dinda:2024kjf,
    author = "Dinda, Bikash R.",
    title = "{A new diagnostic for the null test of dynamical dark energy in light of DESI 2024 and other BAO data}",
    journal = "JCAP",
    volume = "09",
    pages = "062",
    year = "2024"
}

@article{Olivares:2005tb,
    author = "Olivares, German and Atrio-Barandela, Fernando and Pavon, Diego",
    title = "{Observational constraints on interacting quintessence models}",
    journal = "Phys. Rev. D",
    volume = "71",
    pages = "063523",
    year = "2005"
}

@article{Hoerning:2023hks,
    author = "Hoerning, Gabriel A. and Landim, Ricardo G. and Ponte, Luiza O. and Rolim, Raphael P. and Abdalla, Filipe B. and Abdalla, Elcio",
    title = "{Constraints on interacting dark energy revisited: Implications for the Hubble tension}",
    journal = "Phys. Rev. D",
    volume = "112",
    number = "2",
    pages = "023523",
    year = "2025"
}

@article{Benisty:2024lmj,
    author = "Benisty, David and Pan, Supriya and Staicova, Denitsa and Di Valentino, Eleonora and Nunes, Rafael C.",
    title = "{Late-time constraints on interacting dark energy: Analysis independent of $H_0$, $r_d$, and $M_B$}",
    journal = "Astron. Astrophys.",
    volume = "688",
    pages = "A156",
    year = "2024"
}

@article{Valiviita:2008iv,
    author = "Valiviita, Jussi and Majerotto, Elisabetta and Maartens, Roy",
    title = "{Instability in interacting dark energy and dark matter fluids}",
    journal = "JCAP",
    volume = "07",
    pages = "020",
    year = "2008"
}

@article{Gavela:2010tm,
    author = "Gavela, M. B. and Lopez Honorez, L. and Mena, O. and Rigolin, S.",
    title = "{Dark Coupling and Gauge Invariance}",
    journal = "JCAP",
    volume = "11",
    pages = "044",
    year = "2010"
}

@article{deCesare:2021wmk,
    author = "de Cesare, Marco and Wilson-Ewing, Edward",
    title = "{Interacting dark sector from the trace-free Einstein equations: Cosmological perturbations with no instability}",
    journal = "Phys. Rev. D",
    volume = "106",
    number = "2",
    pages = "023527",
    year = "2022"
}

@phdthesis{DaCosta:2014vsr,
    author = "Da Costa, Andr\'e Alencar",
    title = "{Observational Constraints on Models with an Interaction between Dark Energy and Dark Matter}",
    school = "UFMA, Sao Luis",
    year = "2014"
}

@article{Li:2026hwq,
    author = "Li, Xiaolei and Liu, Tonghua and Li, Tian-Nuo and Du, Guo-Hong and Shafieloo, Arman and Biesiada, Marek",
    title = "{Metastability in Emergent Dark Energy: A New Framework Confronting Cosmological Observations}",
    journal = "Astrophys. J. Lett.",
    volume = "1001",
    number = "1",
    pages = "L21",
    year = "2026"
}

@article{Jassal:2004ej,
    author = "Jassal, H. K. and Bagla, J. S. and Padmanabhan, T.",
    title = "{WMAP constraints on low redshift evolution of dark energy}",
    journal = "Mon. Not. Roy. Astron. Soc.",
    volume = "356",
    pages = "L11--L16",
    year = "2005"
}

@article{Chevallier:2000qy,
    author = "Chevallier, Michel and Polarski, David",
    title = "{Accelerating universes with scaling dark matter}",
    journal = "Int. J. Mod. Phys. D",
    volume = "10",
    pages = "213--224",
    year = "2001"
}

@article{SupernovaSearchTeam:1998fmf,
    author = "Riess, Adam G. and others",
    collaboration = "Supernova Search Team",
    title = "{Observational evidence from supernovae for an accelerating universe and a cosmological constant}",
    journal = "Astron. J.",
    volume = "116",
    pages = "1009--1038",
    year = "1998"
}

@article{brout2022pantheon,
  title={The Pantheon+ analysis: cosmological constraints},
  author={Brout, Dillon and Scolnic, Dan and Popovic, Brodie and Riess, Adam G and Carr, Anthony and Zuntz, Joe and Kessler, Rick and Davis, Tamara M and Hinton, Samuel and Jones, David and others},
  journal={The Astrophysical Journal},
  volume={938},
  number={2},
  pages={110},
  year={2022},
  publisher={IOP Publishing}
}

@article{lewis2002cosmological,
  title={Cosmological parameters from CMB and other data: A Monte Carlo approach},
  author={Lewis, Antony and Bridle, Sarah},
  journal={Physical Review D},
  volume={66},
  number={10},
  pages={103511},
  year={2002},
  publisher={APS}
}

@article{lewis2000efficient,
  title={Efficient computation of cosmic microwave background anisotropies in closed Friedmann-Robertson-Walker models},
  author={Lewis, Antony and Challinor, Anthony and Lasenby, Anthony},
  journal={The Astrophysical Journal},
  volume={538},
  number={2},
  pages={473--476},
  year={2000}
}

@article{qu2024atacama,
  title={The Atacama Cosmology Telescope: A measurement of the DR6 CMB lensing power spectrum and its implications for structure growth},
  author={Qu, Frank J and Sherwin, Blake D and Madhavacheril, Mathew S and Han, Dongwon and Crowley, Kevin T and Abril-Cabezas, Irene and Ade, Peter AR and Aiola, Simone and Alford, Tommy and Amiri, Mandana and others},
  journal={The Astrophysical Journal},
  volume={962},
  number={2},
  pages={112},
  year={2024},
  publisher={The American Astronomical Society}
}

@article{madhavacheril2024atacama,
  title={The Atacama Cosmology Telescope: DR6 gravitational lensing map and cosmological parameters},
  author={Madhavacheril, Mathew S and Qu, Frank J and Sherwin, Blake D and MacCrann, Niall and Li, Yaqiong and Abril-Cabezas, Irene and Ade, Peter AR and Aiola, Simone and Alford, Tommy and Amiri, Mandana and others},
  journal={The Astrophysical Journal},
  volume={962},
  number={2},
  pages={113},
  year={2024},
  publisher={The American Astronomical Society}
}

@article{carron2022planck,
  title={Planck integrated Sachs-Wolfe-lensing likelihood and the CMB temperature},
  author={Carron, Julien and Lewis, Antony and Fabbian, Giulio},
  journal={Physical Review D},
  volume={106},
  number={10},
  pages={103507},
  year={2022},
  publisher={APS}
}

@article{carron2022cmb,
  title={CMB lensing from Planck PR4 maps},
  author={Carron, Julien and Mirmelstein, Mark and Lewis, Antony},
  journal={Journal of Cosmology and Astroparticle Physics},
  volume={2022},
  number={09},
  pages={039},
  year={2022},
  publisher={IOP Publishing}
}

@article{rosenberg2022cmb,
  title={CMB power spectra and cosmological parameters from Planck PR4 with CamSpec},
  author={Rosenberg, Erik and Gratton, Steven and Efstathiou, George},
  journal={Monthly Notices of the Royal Astronomical Society},
  volume={517},
  number={3},
  pages={4620--4636},
  year={2022},
  publisher={Oxford University Press}
}

@article{di2021cosmology,
  title={Cosmology Intertwined III: f$\sigma$8 and S8},
  author={Di Valentino, Eleonora and Anchordoqui, Luis A and Akarsu, {\"O}zg{\"u}r and Ali-Haimoud, Yacine and Amendola, Luca and Arendse, Nikki and Asgari, Marika and Ballardini, Mario and Basilakos, Spyros and Battistelli, Elia and others},
  journal={Astroparticle Physics},
  volume={131},
  pages={102604},
  year={2021},
  publisher={Elsevier}
}

@article{Efstathiou2021Detailed,
	author = {Efstathiou, George and Gratton, Steven},
	journal = {The Open Journal of Astrophysics},
	year = {2021},
	month = {aug 17},
	publisher = {Maynooth Academic Publishing},
	title = {A Detailed Description of the CAMSPEC Likelihood Pipeline and a Reanalysis of the Planck High Frequency Maps},
	volume = {4},
}

@article{howlett2012cmb,
  title={CMB power spectrum parameter degeneracies in the era of precision cosmology},
  author={Howlett, Cullan and Lewis, Antony and Hall, Alex and Challinor, Anthony},
  journal={Journal of Cosmology and Astroparticle Physics},
  volume={2012},
  number={04},
  pages={027--027},
  year={2012}
}

@article{lewis2013efficient,
  title={Efficient sampling of fast and slow cosmological parameters},
  author={Lewis, Antony},
  journal={Physical Review D},
  volume={87},
  number={10},
  pages={103529},
  year={2013},
  publisher={APS}
}

@article{torrado2021cobaya,
  title={Cobaya: Code for Bayesian Analysis of hierarchical physical models},
  author={Torrado, Jesus and Lewis, Antony},
  journal={Journal of Cosmology and Astroparticle Physics},
  volume={2021},
  number={05},
  pages={057},
  year={2021},
  publisher={IOP Publishing}
}

@article{rubin2025union,
  title={Union through UNITY: Cosmology with 2000 SNe Using a Unified Bayesian Framework},
  author={Rubin, David and Aldering, Greg and Betoule, Marc and Fruchter, Andy and Huang, Xiaosheng and Kim, Alex G and Lidman, Chris and Linder, Eric and Perlmutter, Saul and Ruiz-Lapuente, Pilar and others},
  journal={The Astrophysical Journal},
  volume={986},
  number={2},
  pages={231},
  year={2025},
  publisher={IOP Publishing}
}

@article{benisty2021quantifying,
  title={Quantifying the $S_8$ tension with the Redshift Space Distortion data set},
  author={Benisty, David},
  journal={Phys. Dark Univ.},
  volume={31},
  pages={100766},
  year={2021},
  publisher={Elsevier}
}

@article{scolnic2022pantheon,
  title={The Pantheon+ analysis: the full data set and light-curve release},
  author={Scolnic, Dan and Brout, Dillon and Carr, Anthony and Riess, Adam G and Davis, Tamara M and Dwomoh, Arianna and Jones, David O and Ali, Noor and Charvu, Pranav and Chen, Rebecca and others},
  journal={The Astrophysical Journal},
  volume={938},
  number={2},
  pages={113},
  year={2022},
  publisher={The American Astronomical Society}
}

@article{aghanim2020planck,
  title={Planck 2018 results-VI. Cosmological parameters},
  author={Aghanim, Nabila and Akrami, Yashar and Ashdown, Mark and Aumont, Jonathan and Baccigalupi, Carlo and Ballardini, Mario and Banday, Anthony J and Barreiro, RB and Bartolo, Nicola and Basak, S and others},
  journal={Astronomy \& Astrophysics},
  volume={641},
  pages={A6},
  year={2020},
  publisher={EDP sciences}
}

@article{heavens2017no,
  title={No evidence for extensions to the standard cosmological model},
  author={Heavens, Alan and Fantaye, Yabebal and Sellentin, Elena and Eggers, Hans and Hosenie, Zafiirah and Kroon, Steve and Mootoovaloo, Arrykrishna},
  journal={Physical review letters},
  volume={119},
  number={10},
  pages={101301},
  year={2017},
  publisher={APS}
}

@article{heavens2017marginal,
  title={Marginal likelihoods from monte carlo markov chains},
  author={Heavens, Alan and Fantaye, Yabebal and Mootoovaloo, Arrykrishna and Eggers, Hans and Hosenie, Zafiirah and Kroon, Steve and Sellentin, Elena},
  journal={arXiv preprint arXiv:1704.03472},
  year={2017}
}

@misc{Li:2025owk,
    author = "Li, Tian-Nuo and Du, Guo-Hong and Li, Yun-He and Wu, Peng-Ju and Jin, Shang-Jie and Zhang, Jing-Fei and Zhang, Xin",
    title = "{Probing the sign-changeable interaction between dark energy and dark matter with DESI baryon acoustic oscillations and DES supernovae data}",
    eprint = "2501.07361",
    archivePrefix = "arXiv",
    primaryClass = "astro-ph.CO",
    month = "1",
    year = "2025"
}

@misc{Pan:2023mie,
    author = "Pan, Supriya and Yang, Weiqiang",
    title = "{On the interacting dark energy scenarios $-$ the case for Hubble constant tension}",
    eprint = "2310.07260",
    archivePrefix = "arXiv",
    primaryClass = "astro-ph.CO",
    month = "10",
    year = "2023"
}

@article{Kumar:2021eev,
    author = "Kumar, Suresh",
    title = "{Remedy of some cosmological tensions via effective phantom-like behavior of interacting vacuum energy}",
    journal = "Phys. Dark Univ.",
    volume = "33",
    pages = "100862",
    year = "2021"
}

@article{Cai:2026swf,
    author = "Cai, Rong-Gen and Wang, Shao-Jiang",
    title = "{The Hubble tension: A decade review}",
    journal = "Res. Astron. Astrophys.",
    volume = "26",
    pages = "084011",
    year = "2026"
}

@article{Pantos:2026koc,
    author = "Pantos, Ioannis and Perivolaropoulos, Leandros",
    title = "{Status of the $S_8$ Tension: A 2026 Review of Probe Discrepancies}",
    journal = "Phys. Dark Univ.",
    volume = "52",
    pages = "102286",
    year = "2026"
}

@article{Murgia:2016ccp,
    author = "Murgia, Riccardo and Gariazzo, Stefano and Fornengo, Nicolao",
    title = "{Constraints on the Coupling between Dark Energy and Dark Matter from CMB data}",
    journal = "JCAP",
    volume = "04",
    pages = "014",
    year = "2016"
}

@article{Kumar:2016zpg,
    author = "Kumar, Suresh and Nunes, Rafael C.",
    title = "{Probing the interaction between dark matter and dark energy in the presence of massive neutrinos}",
    journal = "Phys. Rev. D",
    volume = "94",
    number = "12",
    pages = "123511",
    year = "2016"
}

@article{li2019simple,
  title={A simple phenomenological emergent dark energy model can resolve the Hubble tension},
  author={Li, Xiaolei and Shafieloo, Arman},
  journal={The Astrophysical Journal Letters},
  volume={883},
  number={1},
  pages={L3},
  year={2019},
  publisher={The American Astronomical Society}
}

@article{Neal:2005uqf,
    author = {Neal, Radford M.},
    title = {Taking Bigger Metropolis Steps by Dragging Fast Variables},
    journal = {arXiv preprint},
    eprint = {math/0502099},
    archivePrefix = {arXiv},
    month = feb,
    year = {2005}
}

@article{DES:2025sig,
    author = "Popovic, B. and others",
    collaboration = "DES",
    title = "{The Dark Energy Survey Supernova Program: A Reanalysis Of Cosmology Results And Evidence For Evolving Dark Energy With An Updated Type Ia Supernova Calibration}",
    journal = "Mon. Not. Roy. Astron. Soc.",
    volume = "548",
    pages = "stag632",
    year = "2026"
}

@article{knox2020hubble,
  title={Hubble constant hunter’s guide},
  author={Knox, Lloyd and Millea, Marius},
  journal={Physical Review D},
  volume={101},
  number={4},
  pages={043533},
  year={2020},
  publisher={APS}
}

@article{dembinski2020scikit,
  title={scikit-hep/iminuit: v},
  author={Dembinski, Hans and Ongmongkolkul, Piti and Deil, Christoph and Schreiner, Henry and Feickert, Matthew and Burr, Chris and Watson, Jason and Rost, Fabian and Pearce, Alex and Geiger, Lukas and others},
  journal={Zenodo},
  year={2020}
}

@article{wilks1938large,
  title={The large-sample distribution of the likelihood ratio for testing composite hypotheses},
  author={Wilks, Samuel S},
  journal={The annals of mathematical statistics},
  volume={9},
  number={1},
  pages={60--62},
  year={1938},
  publisher={JSTOR}
}

@article{jedamzik2021reducing,
  title={Why reducing the cosmic sound horizon alone can not fully resolve the Hubble tension},
  author={Jedamzik, Karsten and Pogosian, Levon and Zhao, Gong-Bo},
  journal={Communications Physics},
  volume={4},
  number={1},
  pages={123},
  year={2021},
  publisher={Nature Publishing Group UK London}
}

@article{vagnozzi2023seven,
  title={Seven hints that early-time new physics alone is not sufficient to solve the Hubble tension},
  author={Vagnozzi, Sunny},
  journal={Universe},
  volume={9},
  number={9},
  pages={393},
  year={2023},
  publisher={MDPI}
}

@article{riess2022comprehensive,
  title={A comprehensive measurement of the local value of the Hubble constant with 1 km s$^{-1}$ Mpc$^{-1}$ uncertainty from the Hubble Space Telescope and the SH0ES team},
  author={Riess, Adam G and Yuan, Wenlong and Macri, Lucas M and Scolnic, Dan and Brout, Dillon and Casertano, Stefano and Jones, David O and Murakami, Yukei and Anand, Gagandeep S and Breuval, Louise and others},
  journal={The Astrophysical journal letters},
  volume={934},
  number={1},
  pages={L7},
  year={2022},
  publisher={The American Astronomical Society}
}

@article{camphuis2026spt,
  title={SPT-3G D1: CMB temperature and polarization power spectra and cosmology from 2019 and 2020 observations of the SPT-3G Main field},
  author={Camphuis, Etienne and Quan, W and Balkenhol, Lennart and Khalife, AR and Ge, F and Guidi, F and Huang, N and Lynch, GP and Omori, Y and Trendafilova, C and others},
  journal={Physical Review D},
  volume={113},
  number={8},
  pages={083504},
  year={2026},
  publisher={APS}
}

@article{h0dn2026local,
  title={The Local Distance Network: A community consensus report on the measurement of the Hubble constant at~ 1\% precision},
  journal={Astronomy \& Astrophysics},
  volume={708},
  pages={A166},
  year={2026},
  publisher={EDP Sciences}
}

@article{mackay1992bayesian,
  title={Bayesian interpolation},
  author={MacKay, David JC},
  journal={Neural computation},
  volume={4},
  number={3},
  pages={415--447},
  year={1992},
  publisher={MIT Press, One Rogers Street, Cambridge, MA 02142-1209, USA journals-info~…}
}

@article{kass1995bayes,
  title={Bayes factors},
  author={Kass, Robert E and Raftery, Adrian E},
  journal={Journal of the american statistical association},
  volume={90},
  number={430},
  pages={773--795},
  year={1995},
  publisher={Taylor \& Francis}
}

@article{lewis2025getdist,
  title={GetDist: a Python package for analysing Monte Carlo samples},
  author={Lewis, Antony},
  journal={Journal of Cosmology and Astroparticle Physics},
  volume={2025},
  number={08},
  pages={025},
  year={2025},
  publisher={IOP Publishing}
}

@article{gelman1992inference,
  title={Inference from iterative simulation using multiple sequences},
  author={Gelman, Andrew and Rubin, Donald B},
  journal={Statistical science},
  volume={7},
  number={4},
  pages={457--472},
  year={1992},
  publisher={Institute of Mathematical Statistics}
}

@article{benaoum2022modified,
  title={Modified emergent dark energy and its astronomical constraints},
  author={Benaoum, HB and Yang, Weiqiang and Pan, Supriya and Di Valentino, Eleonora},
  journal={International Journal of Modern Physics D},
  volume={31},
  number={03},
  pages={2250015},
  year={2022},
  publisher={World Scientific}
}

@article{Cai:2025mas,
    author = "Cai, Yifu and Ren, Xin and Qiu, Taotao and Li, Mingzhe and Zhang, Xinmin",
    title = "{The quintom theory of dark energy after DESI DR2}",
    journal = "Natl. Sci. Rev.",
    volume = "13",
    number = "10",
    pages = "nwag115",
    year = "2026"
}

@article{abdul2025desi,
  title={DESI DR2 results. II. Measurements of baryon acoustic oscillations and cosmological constraints},
  author={Abdul Karim, M and Aguilar, J and Ahlen, Steven and Alam, Shadab and Allen, Lori and Prieto, C Allende and Alves, Ot{\'a}vio and Anand, Abhijeet and Andrade, Uendert and Armengaud, E and others},
  journal={Physical Review D},
  volume={112},
  number={8},
  pages={083515},
  year={2025},
  publisher={APS}
}

@article{Yang:2021eud,
    author = "Yang, Weiqiang and Di Valentino, Eleonora and Pan, Supriya and Shafieloo, Arman and Li, Xiaolei",
    title = "{Generalized emergent dark energy model and the Hubble constant tension}",
    journal = "Phys. Rev. D",
    volume = "104",
    number = "6",
    pages = "063521",
    year = "2021"
}

@article{Sahni:1999gb,
    author = "Sahni, Varun and Starobinsky, Alexei A.",
    title = "{The Case for a positive cosmological $\Lambda$ term}",
    journal = "Int. J. Mod. Phys. D",
    volume = "9",
    pages = "373--444",
    year = "2000"
}

@article{Park:2017xbl,
    author = "Park, Chan-Gyung and Ratra, Bharat",
    title = "{Using the tilted flat-$\Lambda$CDM and the untilted non-flat $\Lambda$CDM inflation models to measure cosmological parameters from a compilation of observational data}",
    journal = "Astrophys. J.",
    volume = "882",
    pages = "158",
    year = "2019"
}

@article{Tian:2019enx,
    author = "Ti{\'a}n, S. X.",
    title = "{Cosmological consequences of a scalar field with oscillating equation of state: A possible solution to the fine-tuning and coincidence problems}",
    journal = "Phys. Rev. D",
    volume = "101",
    number = "6",
    pages = "063531",
    year = "2020"
}

@article{Hu:2023jqc,
    author = "Hu, Jian-Ping and Wang, Fa-Yin",
    title = "{Hubble Tension: The Evidence of New Physics}",
    journal = "Universe",
    volume = "9",
    number = "2",
    pages = "94",
    year = "2023"
}

@article{Perivolaropoulos:2021jda,
    author = "Perivolaropoulos, Leandros and Skara, Foteini",
    title = "{Challenges for {\ensuremath{\Lambda}}CDM: An update}",
    journal = "New Astron. Rev.",
    volume = "95",
    pages = "101659",
    year = "2022"
}

@article{Planck:2018vyg,
    author = "Aghanim, N. and others",
    collaboration = "Planck",
    title = "{Planck 2018 results. VI. Cosmological parameters}",
    journal = "Astron. Astrophys.",
    volume = "641",
    pages = "A6",
    year = "2020",
    note = "[Erratum: Astron.Astrophys. 652, C4 (2021)]"
}

@article{Li:2020ybr,
    author = "Li, Xiaolei and Shafieloo, Arman",
    title = "{Evidence for Emergent Dark Energy}",
    journal = "Astrophys. J.",
    volume = "902",
    number = "1",
    pages = "58",
    year = "2020"
}

@inproceedings{SolaPeracaula:2024nsz,
    author = "Sol{\`a} Peracaula, Joan and Moreno-Pulido, Cristian",
    title = "{Vacuum energy and cosmological constant in QFT in curved spacetime}",
    booktitle = "{17th Marcel Grossmann Meeting}: {On Recent Developments in Theoretical and Experimental General Relativity, Gravitation, and Relativistic Field Theories}",
    eprint = "2411.06582",
    archivePrefix = "arXiv",
    primaryClass = "hep-th",
    month = "11",
    year = "2024"
}

@article{Velten:2014nra,
    author = "Velten, H. E. S. and vom Marttens, R. F. and Zimdahl, W.",
    title = "{Aspects of the cosmological {\textquotedblleft}coincidence problem{\textquotedblright}}",
    journal = "Eur. Phys. J. C",
    volume = "74",
    number = "11",
    pages = "3160",
    year = "2014"
}

@article{Copeland:2006wr,
    author = "Copeland, Edmund J. and Sami, M. and Tsujikawa, Shinji",
    title = "{Dynamics of dark energy}",
    journal = "Int. J. Mod. Phys. D",
    volume = "15",
    pages = "1753--1936",
    year = "2006"
}

@article{ratra1988cosmological,
  title={Cosmological consequences of a rolling homogeneous scalar field},
  author={Ratra, Bharat and Peebles, Philip JE},
  journal={Physical Review D},
  volume={37},
  number={12},
  pages={3406},
  year={1988},
  publisher={APS}
}

@article{caldwell2002phantom,
  title={A phantom menace? Cosmological consequences of a dark energy component with super-negative equation of state},
  author={Caldwell, Robert R},
  journal={Physics Letters B},
  volume={545},
  number={1-2},
  pages={23--29},
  year={2002},
  publisher={Elsevier}
}

@article{Ma:1995ey,
    author = "Ma, Chung-Pei and Bertschinger, Edmund",
    title = "{Cosmological perturbation theory in the synchronous and conformal Newtonian gauges}",
    journal = "Astrophys. J.",
    volume = "455",
    pages = "7--25",
    year = "1995"
}

@article{DiValentino:2017iww,
    author = "Di Valentino, Eleonora and Melchiorri, Alessandro and Mena, Olga",
    title = "{Can interacting dark energy solve the $H_0$ tension?}",
    journal = "Phys. Rev. D",
    volume = "96",
    number = "4",
    pages = "043503",
    year = "2017"
}

@article{Vagnozzi:2018jhn,
    author = "Vagnozzi, Sunny and Dhawan, Suhail and Gerbino, Martina and Freese, Katherine and Goobar, Ariel and Mena, Olga",
    title = "{Constraints on the sum of the neutrino masses in dynamical dark energy models with $w(z) \geq -1$ are tighter than those obtained in $\Lambda$CDM}",
    journal = "Phys. Rev. D",
    volume = "98",
    number = "8",
    pages = "083501",
    year = "2018"
}

@article{Vagnozzi:2019ezj,
    author = "Vagnozzi, Sunny",
    title = "{New physics in light of the $H_0$ tension: An alternative view}",
    journal = "Phys. Rev. D",
    volume = "102",
    number = "2",
    pages = "023518",
    year = "2020"
}

@article{Alestas:2020mvb,
    author = "Alestas, G. and Kazantzidis, L. and Perivolaropoulos, L.",
    title = "{$H_0$ tension, phantom dark energy, and cosmological parameter degeneracies}",
    journal = "Phys. Rev. D",
    volume = "101",
    number = "12",
    pages = "123516",
    year = "2020"
}

@article{Banerjee:2020xcn,
    author = "Banerjee, Aritra and Cai, Haiying and Heisenberg, Lavinia and Colg{\'a}in, Eoin {\'O}. and Sheikh-Jabbari, M. M. and Yang, Tao",
    title = "{Hubble sinks in the low-redshift swampland}",
    journal = "Phys. Rev. D",
    volume = "103",
    number = "8",
    pages = "L081305",
    year = "2021"
}

@article{Lee:2022cyh,
    author = "Lee, Bum-Hoon and Lee, Wonwoo and Colg{\'a}in, Eoin {\'O}. and Sheikh-Jabbari, M. M. and Thakur, Somyadip",
    title = "{Is local H $_{0}$ at odds with dark energy EFT?}",
    journal = "JCAP",
    volume = "04",
    number = "04",
    pages = "004",
    year = "2022"
}

@article{pantos2026status,
  title={Status of the S8 tension: A 2026 review of probe discrepancies},
  author={Pantos, Ioannis and Perivolaropoulos, Leandros},
  journal={Physics of the Dark Universe},
  pages={102286},
  year={2026},
  publisher={Elsevier}
}

@article{wright2025kids,
  title={KiDS-Legacy: Cosmological constraints from cosmic shear with the complete Kilo-Degree Survey},
  author={Wright, Angus H and St{\"o}lzner, Benjamin and Asgari, Marika and Bilicki, Maciej and Giblin, Benjamin and Heymans, Catherine and Hildebrandt, Hendrik and Hoekstra, Henk and Joachimi, Benjamin and Kuijken, Konrad and others},
  journal={Astronomy \& Astrophysics},
  volume={703},
  pages={A158},
  year={2025},
  publisher={EDP Sciences}
}

@misc{DES:2026fyc,
    author = "Abbott, T. M. C. and others",
    collaboration = "DES",
    title = "{Dark Energy Survey Year 6 Results: Cosmological Constraints from Galaxy Clustering and Weak Lensing}",
    eprint = "2601.14559",
    archivePrefix = "arXiv",
    primaryClass = "astro-ph.CO",
    reportNumber = "DES-2025-0929, FERMILAB-PUB-26-0026-PPD",
    month = "1",
    year = "2026"
}

@article{chaussidon2025early,
  title={Early time solution as an alternative to the late time evolving dark energy with DESI DR2 BAO},
  author={Chaussidon, E and White, M and De Mattia, A and Gsponer, R and Ahlen, S and Bianchi, D and Brooks, D and Claybaugh, T and Cole, S and Cuceu, A and others},
  journal={Physical Review D},
  volume={112},
  number={6},
  pages={063548},
  year={2025},
  publisher={APS}
}

@article{poulin2019early,
  title={Early dark energy can resolve the Hubble tension},
  author={Poulin, Vivian and Smith, Tristan L and Karwal, Tanvi and Kamionkowski, Marc},
  journal={Physical review letters},
  volume={122},
  number={22},
  pages={221301},
  year={2019},
  publisher={APS}
}

@article{Colgain:2025nzf,
    author = "Colg{\'a}in, Eoin {\'O}. and Pourojaghi, Saeed and Sheikh-Jabbari, M. M. and Yin, Lu",
    title = "{How much has DESI dark energy evolved since DR1?}",
    journal = "Phys. Dark Univ.",
    volume = "52",
    pages = "102268",
    year = "2026"
}

@article{Diaz-Pachon:2024nsq,
    author = {D{\'\i}az-Pach{\'o}n, Daniel Andr{\'e}s and H{\"o}ssjer, Ola and Mathew, Calvin},
    title = "{Is It Possible to Know Cosmological Fine-tuning?}",
    journal = "Astrophys. J. Suppl.",
    volume = "271",
    number = "2",
    pages = "56",
    year = "2024"
}

\end{document}